\documentclass[twocolumn,twocolappendix,trackchanges]{aastex701}
\usepackage{CJK}

\begin{document}

\title{GalaxyFriends: Accelerating the Identification of Rare Objects in Photometric Catalogs with Machine Learning}

\author[0000-0001-7658-9710]{Anavi Uppal}
\email[show]{anuppal@ucsc.edu}
\affiliation{Department of Astronomy and Astrophysics, University of California Santa Cruz, 1156 High Street, Santa Cruz, CA 95064, USA}

\author[0000-0002-4271-0364]{Brant E. Robertson}
\email[]{brant@ucsc.edu}
\affiliation{Department of Astronomy and Astrophysics, University of California Santa Cruz, 1156 High Street, Santa Cruz, CA 95064, USA}
\affiliation{Institute of Astronomy, University of Cambridge, Madingley Road, Cambridge CB3 0HA, UK}

\author[0000-0002-3642-2446]{Tobias J. Looser}
\email[]{tjl54@cam.ac.uk}
\affiliation{Center for Astrophysics $|$ Harvard \& Smithsonian, 60 Garden St., Cambridge MA 02138 USA}

\author[0009-0006-4365-2246]{Petra Mengistu}
\email[]{pmengist@ucsc.edu}
\affiliation{Department of Astronomy and Astrophysics, University of California Santa Cruz, 1156 High Street, Santa Cruz, CA 95064, USA}

\author[0009-0009-8105-4564]{Qiao Duan}
\email[]{qd231@cam.ac.uk}
\affiliation{Kavli Institute for Cosmology, University of Cambridge, Madingley Road, Cambridge, CB3 0HA, UK}
\affiliation{Cavendish Laboratory - Astrophysics Group, University of Cambridge, 19 JJ Thomson Avenue, Cambridge, CB3 0HE, UK}

\author[0000-0002-9081-2111]{James A. A. Trussler}
\email[]{james.trussler@cfa.harvard.edu}
\affiliation{Center for Astrophysics $|$ Harvard \& Smithsonian, 60 Garden St., Cambridge MA 02138 USA}

\author[0009-0006-0036-1991]{Elster C. Young}
\email[]{gcy@cordanyoung.com}
\affiliation{Pacific Collegiate School, 3004 Mission St, Santa Cruz, CA 95060}

\author[0000-0003-2709-2913]{Sophia Geris}
\email[]{ssjg2@cam.ac.uk}
\affiliation{Kavli Institute for Cosmology, University of Cambridge, Madingley Road, Cambridge, CB3 0HA, UK}
\affiliation{Cavendish Laboratory - Astrophysics Group, University of Cambridge, 19 JJ Thomson Avenue, Cambridge, CB3 0HE, UK}

\author[0000-0002-8651-9879]{Andrew J. Bunker}
\email[]{andy.bunker@physics.ox.ac.uk}
\affiliation{Department of Physics, University of Oxford, Denys Wilkinson Building, Keble Road, Oxford OX1 3RH, UK}

\author[0000-0001-6301-3667]{Courtney Carreira}
\email[]{ccarreir@ucsc.edu}
\affiliation{Department of Astronomy and Astrophysics, University of California Santa Cruz, 1156 High Street, Santa Cruz, CA 95064, USA}

\author[0000-0003-4565-8239]{Kevin Hainline}
\email[]{kevinhainline@arizona.edu}
\affiliation{Steward Observatory, University of Arizona, 933 N. Cherry Avenue, Tucson, AZ 85721, USA}

\author[0000-0001-7673-2257]{Zhiyuan Ji}
\email[]{zhiyuanji@arizona.edu}
\affiliation{Steward Observatory, University of Arizona, 933 N. Cherry Avenue, Tucson, AZ 85721, USA}

\author[0000-0002-4985-3819]{Roberto Maiolino}
\email[]{rm665@cam.ac.uk}
\affiliation{Kavli Institute for Cosmology, University of Cambridge, Madingley Road, Cambridge, CB3 0HA, UK}
\affiliation{Cavendish Laboratory - Astrophysics Group, University of Cambridge, 19 JJ Thomson Avenue, Cambridge, CB3 0HE, UK}
\affiliation{Department of Physics and Astronomy, University College London, Gower Street, London WC1E 6BT, UK}

\author[0000-0002-5104-8245]{Pierluigi Rinaldi}
\email[]{prinaldi@utexas.edu}
\affiliation{Department of Astronomy, The University of Texas at Austin, Austin, TX 78712, USA}
\affiliation{Cosmic Frontier Center, The University of Texas at Austin, Austin, TX 78712, USA}

\author[0000-0002-8224-4505]{Sandro Tacchella}
\email[]{st578@cam.ac.uk}
\affiliation{Kavli Institute for Cosmology, University of Cambridge, Madingley Road, Cambridge, CB3 0HA, UK}
\affiliation{Cavendish Laboratory, University of Cambridge, 19 JJ Thomson Avenue, Cambridge, CB3 0HE, UK}

\author[0000-0003-2919-7495]{Christina C. Williams}
\email[]{christina.williams@noirlab.edu}
\affiliation{NSF National Optical-Infrared Astronomy Research Laboratory, 950 North Cherry Avenue, Tucson, AZ 85719, USA}

\author[0000-0001-9262-9997]{Christopher N. A. Willmer}
\email[]{cnaw@as.arizona.edu}
\affiliation{Steward Observatory, University of Arizona, 933 N. Cherry Avenue, Tucson, AZ 85721, USA}

\author[0000-0002-8876-5248]{Zihao Wu}
\email[]{zihao.wu@cfa.harvard.edu}
\affiliation{Center for Astrophysics $|$ Harvard \& Smithsonian, 60 Garden St., Cambridge MA 02138 USA}

\begin{abstract}

With the rise of large telescope surveys, searches for new examples of objects of interest have become increasingly computationally-expensive. Effectively leveraging the full power of these survey datasets requires us to design a way to efficiently and inexpensively expand samples of rare object candidates, even when we may only have one candidate currently identified. We present a framework called GalaxyFriends that uses Uniform Manifold Approximation and Projection (UMAP) to perform a similarity search for objects within a photometric catalog. This framework reduces the JWST Advanced Deep Extragalactic Survey (JADES) Data Release 5 (DR5) photometric catalog into a three-dimensional UMAP embedding, and we find that objects that lie near each other in this lower-dimensional map appear visually similar to each other, and also have similar SEDs and object classifications. This map enables the efficient identification of collections of galaxies whose commonalities are not immediately obvious at the catalog level. We demonstrate use-cases for this framework by using GalaxyFriends to identify new mini-quenched galaxy candidates and little red dot candidates missed by other selection methods, and such searches can be expanded to many photometrically-defined object classes. This machine learning framework can be applied to accelerate object identification in large upcoming surveys such as those from the Vera C. Rubin Observatory and the Nancy Grace Roman Space Telescope, and is advantageous for efficiently and inexpensively identifying objects for spectroscopic follow-up.

\end{abstract}


\section{Introduction} 

Over the past two decades, large sky surveys such as the Sloan Digital Sky Survey \citep[SDSS, ][]{sdss}, Pan-STARRS \citep{panstarrs}, and \textit{Gaia} \citep{gaia} have changed the data landscape of astronomy, and  larger upcoming surveys will further revolutionize the array of possible scientific investigations \citep{survey_review}. The Vera C. Rubin Observatory's Legacy Survey of Space and Time \citep[LSST, ][]{rubin_observatory} began operations in June 2026 and will produce $\sim 10$ terabytes of data per night for the rest of its planned ten-year survey, observing an estimated 20 billion galaxies. The \textit{Nancy Grace Roman Space Telescope} had its first-look image release in December 2026, and its High-Latitude Wide-Area Survey will image $>$10\% of the sky and survey $\sim 600$ million galaxies \citep{roman_survey}. 

These large datasets will provide a wealth of information on rare or hitherto unknown galaxies across an unprecedented area of sky in a range of different astrophysical environments. For example, explorations into data from the \textit{James Webb Space Telescope} \citep[JWST, ][]{jwst} revealed a class of mysterious high-redshift compact objects dubbed Little Red Dots \citep[LRDs, ][]{labbePopulationRedCandidate2023, lrds, Kocevski2025}. Since their initial discovery, follow-up studies have found more examples of LRDs across different JWST datasets that display a wide range of characteristics \citep{lrds, rinaldiNotJustADot2025}. To reveal which physical mechanisms are creating LRDs, it will be necessary to find and analyze as many examples of the class as possible. JWST has also revealed a new class of galaxies dubbed mini-quenched galaxies \citep{mini-quenched} which are galaxies that experiencing temporary ``mini-quenching" events. These off-burst systems are critical for understanding galaxy formation because they reveal old stellar populations that are typically hidden in bursting systems \citep{more_miniquenched}. Therefore, there is an immediate need for a way to accelerate the identification of these rare objects.

Unsupervised machine learning algorithms could be well-suited for this identification task. These algorithms are useful for finding structures or patterns in data that are not pre-labeled, which makes it advantageous for efficiently finding new examples of existing objects without building the extensive training samples required for supervised machine learning algorithm strategies \citep{unsupervised_astronomy}. Dimensionality reduction algorithms represent one subclass of unsupervised machine learning algorithms, which can reduce large multi-dimensional datasets (such as multi-column photometric catalogs with flux, size, and shape measurements in many different filters) into lower-dimensional spaces while still preserving the character of the relationships present in the original high-dimensional dataset. Dimensionality reduction algorithms allow for high-dimensional datasets to be displayed and analyzed in visually-interpretable spaces, such as 2D or 3D.

Principal Component Analysis \citep[PCA, ][]{pca} is one of the simplest and most commonly-used dimensionality reduction techniques that identifies the directions of maximum variance within a dataset. However, PCA remains limited to finding linear relationships, which may not be sufficient for complex datasets. T-distributed stochastic neighbor embedding \citep[t-SNE,][]{tsne} has an advantage over PCA in that it can probe nonlinear relationships. However, t-SNE tends to over-emphasize local structure over global structure in the data. 

Uniform Manifold Approximation and Projection for Dimension Reduction \citep[UMAP,][]{UMAP} is another unsupervised machine learning algorithm for dimensionality reduction. Similar to t-SNE, it can find and preserve nonlinear relationships in datasets by learning the shape of the dataset's high-dimensional manifold, but it prioritizes both local and global structure, and has a much more efficient runtime than t-SNE for large datasets \citep{UMAP}. 

Given the wealth of extragalactic data currently in hand and on the horizon, we explore using UMAP to facilitate efficient object searches in large photometric catalogs. In this paper, we use UMAP to perform dimensionality reduction on photometric catalog data from the JWST Advanced Deep Extragalactic Survey \citep[JADES;][]{bunker_jades_2020, jades_overview, rieke_2023} Data Release 5 \citep[DR5, ][]{johnson_2026, robertson_2026} into a three-dimensional map that illustrates the high-dimensional nonlinear relationships present in the data. This map provides a summary of the most important characteristics in the input dataset, allowing queries to efficiently identify objects that are proximate in this latent space and enabling the discovery of groups of sources whose commonalities are not obvious at the catalog level. For rare objects, UMAP-based similarity searches allow for larger samples to be constructed from just one known example. This methodology facilitates the efficient selection of targets for spectroscopic follow-up.

We also present an interactive framework called GalaxyFriends that allows users to query our UMAP embedding for a target object ID and returns the objects that are most similar to it in the embedding. This allows for easy utilization of the latent space and facilitates efficient identification of rare object candidates.

By constructing a similarity map learned from \textit{all} the data, the UMAP method limits how biases from science-case-specific selection criteria can affect the creation of object samples. UMAP-based similarity searches can just as easily be used to find types of galaxies, stars, or even data-quality issues like diffraction spikes or hot pixels that may be recorded in the catalog.

In Section \ref{sec:data}, we summarize the properties of the JADES DR5 photometric catalog, which includes data from both JWST and the \textit{Hubble Space Telescope} (HST). In Section \ref{sec:methods}, we detail the creation of our UMAP latent space, including the data curation performed and the UMAP hyperparameters used. In Section \ref{sec:results}, we display the UMAP embeddings of JADES DR5 and present the publicly-available GalaxyFriends framework. We also show that this UMAP-based similarity search successfully identifies objects that are similar both photometrically and morphologically, solely from photometric catalog information. We then present how GalaxyFriends can be used to expand samples of rare objects without creating a complex selection function. In Section \ref{sec:discussion}, we discuss the benefits and drawbacks of this UMAP-based similarity search, and also describe other configurations of our UMAP input dataset that we considered but ultimately decided against. Finally, in Section \ref{sec:summary}, we summarize our findings on why a UMAP-based similarity search is an efficient and relatively simple way to perform a search for examples of rare objects in large photometric catalogs.

\section{Data} \label{sec:data}

We perform UMAP dimensionality reduction on data from the JADES DR5 photometric catalog \citep{robertson_2026}\footnote{JADES: \href{https://doi.org/10.17909/8tdj-8n28}{https://doi.org/10.17909/8tdj-8n28}} measured from the JADES DR5 mosaics \citep{johnson_2026}. The JADES program was designed to explore galaxy evolution from high redshifts to cosmic noon \citep{jades_overview}, and includes JWST Near-Infrared Camera \citep[NIRCam, ][]{nircam} observations in The Great Observatories Origins Deep Survey South (GOODS-S) and North (GOODS-N) fields \citep{Giavalisco2004}, which correspond to the same regions as the Hubble Deep Field \citep[HDF, ][]{hdf} and Hubble Ultra Deep Field \citep[HUDF, ][]{hudf}, respectively. JADES combines Cycle 1 guaranteed time observations from the NIRCam and NIRSpec instrument development teams with additional observations in Cycles 2 and 3 from affiliated guest observer programs \citep{eisenstein_jades_origins, jades_overview}. Data from other JWST surveys that overlap with the JADES footprint have been reduced with the same pipeline as the core JADES data. This includes data from the JWST Extragalactic Medium-band Survey \citep[JEMS, ][]{jems}, the Prime Extragalactic Areas for Reionization and Lensing Science (PEARLS) Survey \citep{pearls}, the First Reionization Epoch Spectroscopically Complete Observations (FRESCO) Survey \citep{fresco}, the Next Generation Deep Extragalactic Exploratory Public (NGDEEP) Survey \citep{ngdeep}, the Public Observation Pure Parallel Infrared Emission-Line Survey \citep[POPPIES, ][]{poppies}, the Bias-free Extragalactic Analysis for Cosmic Origins with NIRCam (BEACON) survey \citep{beacon}, the Parallel wide-Area Nircam Observations to Reveal And Measure the Invisible Cosmos (PANORAMIC) Survey \citep{panoramic}, the Slitless Areal Pure-Parallel HIgh-Redshift Emission Survey \citep[SAPPHIRES, ][]{sapphires}, the Complete NIRCam Grism Redshift Survey \citep[CONGRESS, Sun et al. in prep, ][]{Lin2026}), and the MIRI Deep Imaging Survey \citep[MIDIS, ][]{midis}.

The JADES DR5 imaging mosaics in GOODS-S and GOODS-N both include imaging in all NIRCam wide-band filters (F070W, F090W, F115W, F150W, F200W, F277W, F356W, and F444W). GOODS-S has imaging in most medium-band filters (F162M, F182M, F210M, F250M, F300M, F335M, F410M, F430M, F460M, and F480M), while GOODS-N has imaging in fewer medium-band filters (F162M, F182M, F210M, F300M, F335M, F410M, F430M, and F460M). The deepest image goes to a depth of 30.07 mag at F277W \citep{robertson_2026}, while the medium depth tier of imaging goes down to 29.1 mag at F277W \citep{jades_overview}. JADES image reduction and mosaic creation are described in \citet{johnson_2026}, and source detection and photometry are described in \citet{robertson_2026}.

The JADES DR5 photometric catalogs also include observations made with HST, which provides variable coverage across GOODS-N and GOODS-S in 9 filters (ACS/F435W, F606W, F775W, F814W, F850LP, and WFC3/F105W, F125W, F140W, F160W) compiled as the Hubble Legacy Fields \citep{hlf1, hlf2}. Combined with JWST bands, these data provide up to 27 total filters of JWST/NIRCam, HST/ACS, and HST/WFC3 catalog information. 

\section{Methods} \label{sec:methods}

To successfully process the JADES DR5 photometric catalog data with UMAP, we first standardize the input columns as UMAP cannot run with NaNs or missing data. We also remove noisy and high-flagged objects from the input dataset to prevent UMAP from learning from low-confidence data (detailed in Section \ref{sec:curation}).

\subsection{Catalog data included in the UMAP} \label{catalog-data-included}

\begin{table}[]
\centering
\resizebox{\columnwidth}{!}{%
\begin{tabular}{l|ll}
Information type    & Data                 &  \\ \hline \hline
Brightness          & F444W flux (nJy)     &  \\ \cline{1-2}
Shape               & Kron radius (arcsec) &  \\
                    & Axis ratio          &  \\ \cline{1-2}
JWST color          & F090W / F444W        &  \\
                    & F115W / F444W        &  \\
                    & F150W / F444W        &  \\
                    & F182M / F444W        &  \\
                    & F200W / F444W        &  \\
                    & F277W / F444W        &  \\
                    & F335M / F444W        &  \\
                    & F356W / F444W        &  \\
                    & F410M / F444W        &  \\ \cline{1-2}
HST color           & F435W / F444W        &  \\
                    & F606W / F444W        &  \\
                    & F775W / F444W        &  \\
                    & F814W / F444W        &  \\
                    & F850LP / F444W       &  \\
                    & F105W / F444W        &  \\
                    & F125W / F444W        &  \\
                    & F140W / F444W        &  \\
                    & F160W / F444W        &  \\ \cline{1-2}
Redshift (optional) & EAZY photo-$z$       & 
\end{tabular}%
}
\caption{The JADES DR5 photometric catalog data included as inputs to generate the UMAP embeddings in this paper. All fluxes are Kron fluxes. Details on radius and axis ratio calculation are presented in Section \ref{catalog-data-included}. Photo-$z$ was only included in one of the two UMAP embeddings presented in this paper. Details on photo-$z$ calculations in the JADES catalog may be found in \citet{robertson_2026}, using the \texttt{EAZY} \citep{eazy} template set from \citet{hainline_2024}.}
\label{tab:input-data}
\end{table}

In this paper, we use fluxes from the ellipsoidal Kron \citep{kron_1980} aperture measurements provided in the JADES DR5 photometric catalog. We include 21 total columns of catalog-derived information: F444W flux (nJy), flux ratios with F444W for 9 other JWST filters (F090W, F115W, F150W, F182M, F200W, F277W, F335M, F356W, F410M) and 9 HST filters (F435W, F606W, F775W, F814W, F850LP, F105W, F125W, F140W, F160W), Kron radius (arcsec), and axis ratio. Our justification for choosing these 19 JWST and HST filters is explained in Section \ref{sec:curation}. The flux ratios function as color measurements with respect to F444W. Optionally, we also include photometric redshift (photo-$z$) as the 22nd input column. All of these data are summarized in Table \ref{tab:input-data}.

The axis ratio is calculated as the length of the fitted Kron ellipse's semi-minor axis $b$ divided by the length of the semi-major axis $a$, which are provided in the JADES photometric catalog \citep{robertson_2026}. The Kron radius is calculated as $2.5 \cdot$ \texttt{R\_KRON\_U} $\cdot \sqrt{a \cdot b}$, where \texttt{R\_KRON\_U} is from the catalog.  We use the photo-$z$ calculations provided in the JADES catalog, which were done using the \texttt{EAZY} \citep{eazy} template set from \citet{hainline_2024}. The photo-$z$ values listed in the catalog are \texttt{EAZY} $z_a$, which correspond to the template fits with the smallest $\chi^2$.

\subsection{Data curation and preprocessing} \label{sec:curation}

JADES DR5 is made up of many observations acquired in many different filters, and therefore the filter coverage and depth of the JADES footprint is non-uniform. In order to perform cuts based on data availability and quality, we use the filter-specific flags provided for each filter in the JADES DR5 photometric catalog (e.g., for F090W, the associated flag is \texttt{FLAG\_F090W}). Each flag is defined as the number of bad or missing pixels in a region that covers the object's bounding box plus a 10-pixel border \citep{robertson_2026}. For the purposes of our data curation, if an object has a filter flag that corresponds to $\geq 25 \%$ of the pixels in this area, we consider that filter of information to be ``missing." 

We first eliminate any objects that have missing F444W, F200W, or F090W fluxes, as these are the filters that anchor the RGB cutouts for each object. We then discard any objects that have a signal-to-noise ratio (SNR) less than 5 in F444W to remove the noisiest objects. We do not impose an SNR floor in any other filter. From this dataset, we then count how many objects are missing data in each filter in the JADES dataset. If a filter is missing for $\gtrsim 50\%$ of objects, we deem it to have insufficient coverage and do not include that filter in the UMAP. This cut removes F070W, F162M, F210M, F250M, F300M, F430M, F460M, and F480M from our consideration.

UMAP becomes more robust to the effects of noise when performed on an input sample with a large number of data points \citep{UMAP}. To provide a good balance between preserving as many objects as possible for UMAP but also discarding objects that have too much missing data, we discard any objects that have missing fluxes for $> 3$ filters in our filter set in Table \ref{tab:input-data}. We perform log-linear interpolation to fill in flux values for any objects that have missing data in only 1-3 filters. Using interpolation allows us to keep 51,024 additional objects our dataset.

All of our cuts result in a final dataset of 99,096 objects. The faintest F444W flux contained in the sample is 3.74 nJy. After these cuts, we then standardize the UMAP input columns by moving the mean to 0 and scaling to unit variance. This allows UMAP to treat each input feature similarly, regardless of their units or range of values. 

Note that we purposely do not remove artifacts that exist in the photometric catalog, such as hot pixels and diffraction spikes. As seen in Section \ref{sec:results}, UMAP isolates these objects into a distinct part of the latent space without any need for our intervention.

\subsection{UMAP} \label{sec:brief_umap}

UMAP \citep{UMAP} is an unsupervised machine learning algorithm that performs nonlinear dimensionality reduction by learning the manifold shape of a high-dimensional dataset and aiming to reproduce those relationships in a low-dimensional embedding. The shape of a UMAP embedding can be adjusted by four main user-specified parameters: \texttt{n\_components}, \texttt{n\_neighbors}, \texttt{min\_dist}, and \texttt{random\_state}. \texttt{n\_components} sets the dimension of the embedding space. \texttt{n\_neighbors} can be tuned to adjust whether the embedding should prioritize global or local relationships from the original dataset. \texttt{min\_dist} controls how closely-spaced points are allowed to sit in the latent space. To make the results of UMAP fully reproducible, the user must set a consistent value for the \texttt{random\_state} parameter. UMAP is a stochastic algorithm and so different UMAP runs can otherwise result in slightly different embeddings \citep{UMAP}.

We use the hyperparameter values listed in Table \ref{Tab:hyperparameters} for our embeddings. We choose \texttt{n\_components} $= 3$ to keep the latent space to a visually-interpretable dimensionality, while also providing one more dimension of information than a 2D latent space. Similarly to \citet{3dumap_example}, our initial explorations with using a \texttt{n\_components} $= 2$ UMAP revealed that reduction to a 2D space was an oversimplification and forced the omission of important relationships from the original high-dimensional photometric catalog. 

We choose \texttt{n\_neighbors} $=30$ in order to better capture global structure in the data and not overly focus on local structure, in an attempt to emphasize completeness over purity. Tests with lower values of \texttt{n\_neighbors} resulted in outlying clusters of data in the embedding that should have been located closer to other similar astronomical objects. 

We choose \texttt{min\_dist} $=0.01$ in order to make the fine-grained structure of the latent space more visible. However, we refrain from using the minimum value of 0.0 to avoid the possibility of having perfectly-overlapping points in the embedding, which would make it more difficult to visually interpret.

The numerical axes of a UMAP-created latent space are not interpretable like they are for PCA. Unlike PCA, UMAP can represent nonlinear relationships, and so the linear coordinate axes of the lower-dimensional latent space do not correspond to features in the original higher-dimensional dataset \citep{UMAP}. 

A more detailed summary of the UMAP algorithm and its hyperparameters is presented in Appendix \ref{sec:umap}.

\begin{table}
\centering
\begin{tabular}{c|c}
Hyperparameter & Value \\ \hline \hline
\texttt{n\_components}  & 3     \\ \hline
\texttt{n\_neighbors}   & 30    \\ \hline
\texttt{min\_dist}      & 0.01  \\ \hline
\texttt{random\_state}  & 13    \\ \hline
\end{tabular}
\caption{The hyperparameters used to generate the UMAP embeddings in this paper.}
\label{Tab:hyperparameters}
\end{table}

\section{Results} \label{sec:results}

\begin{figure}
    \centering
    \includegraphics[width=\linewidth]{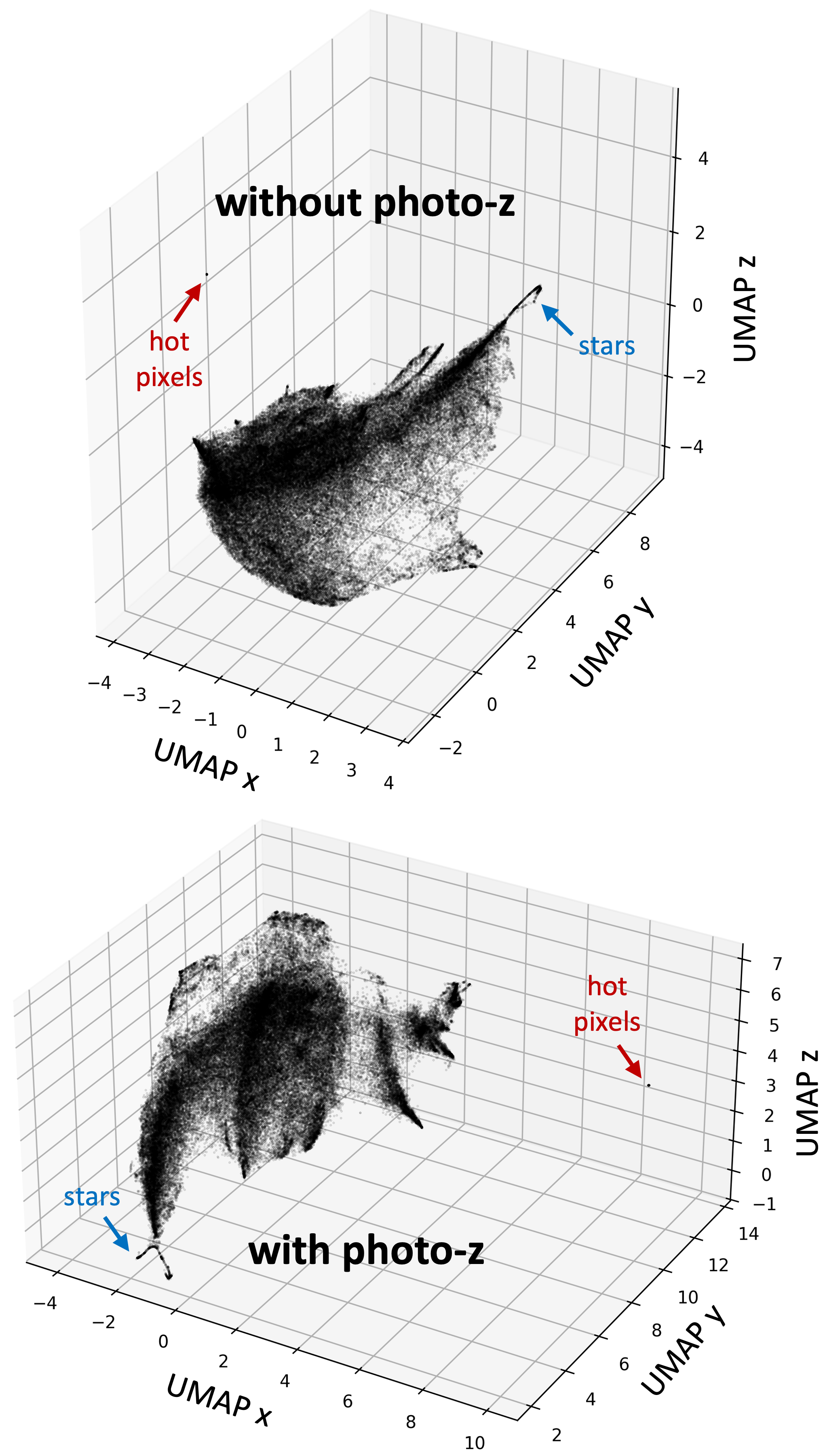}
    \caption{The UMAP embeddings created in this paper, with photo-$z$ included (bottom) and without photo-$z$ included (top). The small cluster of points at the distant top of the non-photo-$z$ UMAP and to the far right of the photo-$z$ UMAP are hot pixels (labeled in red) that were included as detected objects in the JADES DR5 catalog. Confirmed stars (labeled in blue) are largely located in the arm to the top right of the non-photo-$z$ embedding, and the two arms at the bottom of the photo-$z$ embedding largely consist of confirmed stars. More information on the location of stars in the embedding can be found in Section \ref{sec:star-galaxy}.}
    \label{fig:3d_umaps}
\end{figure}

In Figure \ref{fig:3d_umaps}, we display the two 3D UMAP embeddings created with the catalog data presented in Table \ref{tab:input-data} and the hyperparameters in Table \ref{Tab:hyperparameters} via the methodology described in Section \ref{sec:methods}. We generate one embedding with photo-$z$ measurements and one without, as we find that photo-$z$ is very beneficial for certain object searches, but produces unhelpful results for objects where the photo-$z$ are poorly constrained. Photo-$z$ is particularly unreliable for searches for stars and brown dwarfs, as photo-$z$ estimates are intended to describe galaxies. We make both embeddings and the input data columns available for download on Zenodo\footnote{\href{https://doi.org/10.5281/zenodo.24986362}{https://doi.org/10.5281/zenodo.24986362}}.

UMAP performed this dimensionality reduction very efficiently --- after data preprocessing, the non-photo-$z$ embedding took 32 seconds and the with-photo-$z$ embedding took 33 seconds to calculate on an Apple M2 processor. Note that this runtime is longer because of our decision to specify a \texttt{random\_state}. Without a specified seed, each embedding takes only 10 seconds to calculate.

\begin{figure*}
    \centering
    \includegraphics[width=1\linewidth]{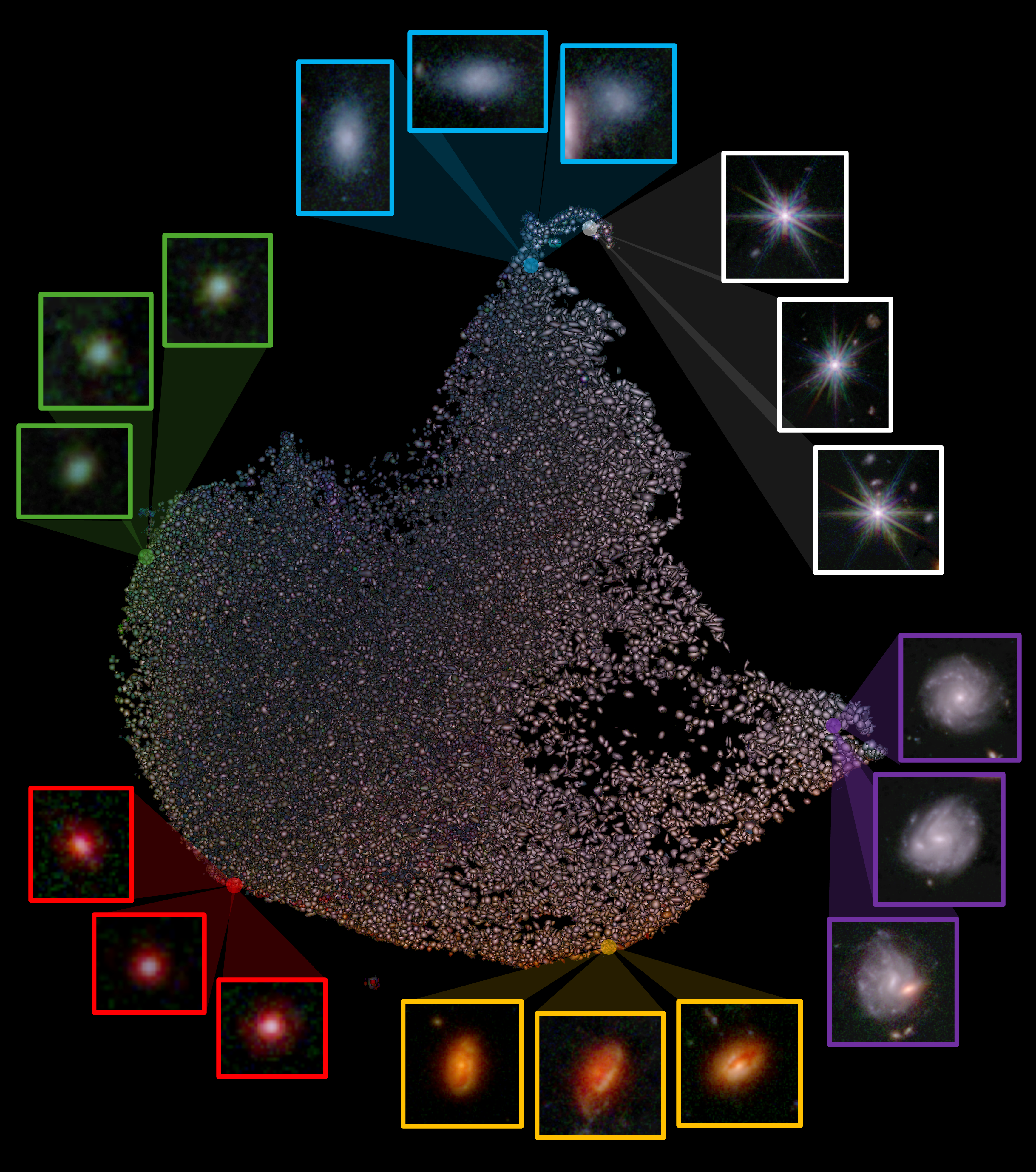}
    \caption{2D projection (axes UMAP $x$ and UMAP $y$) of the 3D UMAP non-photo-$z$ embedding of photometric data on 99,096 objects from JADES DR5, with background-removed RGB cutouts (JWST/NIRCam F444W/F200W/F090W) displayed at each object's location in the latent space. Note that relative object sizes have not been preserved in this figure. Pullout images show that objects near each other in the latent space look similar to each other in both color and morphology, and look different from objects in other sections of the map. Most of the galaxies lie along a continuous distribution in the latent space, but some objects are well-separated: nearly all stars live in the loop at the top of the embedding, and hot pixels reside in a small island at the very bottom.}
    \label{fig:pullout_figure}
\end{figure*}

The UMAP embedding co-spatially locates objects that are visually similar to each other, as seen in the collage in Figure \ref{fig:pullout_figure}. Note that this is true despite the fact that the UMAP algorithm was not given the images of the objects, only their photometric catalog data. Stars are located in one loop of the embedding (see Section \ref{sec:star-galaxy} for more information), and the rest of the embedding localizes different types of objects based on their photometric catalog characteristics. Necessarily, this means that the objects with fewer close neighbors in the latent space (located on the outskirts of the main embedding cluster) are more unique in the dataset. As seen in Figure \ref{fig:pullout_figure}, the center of the embedding is dominated by dimmer, less visually-distinct sources that share characteristics with many objects in the catalog. Outlier objects are isolated from the rest of the embedding, such as the island of hot pixel objects at the bottom of the latent space in Figure \ref{fig:pullout_figure}. The embedding also shows striking gradients in object color across the latent space.

The embedding is functionally performing a similarity calculation between the objects in the JADES catalog by using their brightnesses (unscaled F444W fluxes), shapes and sizes (ellipticities and Kron radii), and spectral energy distributions (colors in 18 other JWST and HST fluxes with respect to F444W). Therefore, in the embedding's coordinate space, proximate objects are ``similar" to each other. We can utilize this fact in order to perform a search for desired objects in the photometric catalog.  

\subsection{GalaxyFriends} \label{sec:galaxyfriends}

\begin{figure*}[]
    \centering
    \includegraphics[width=\linewidth]{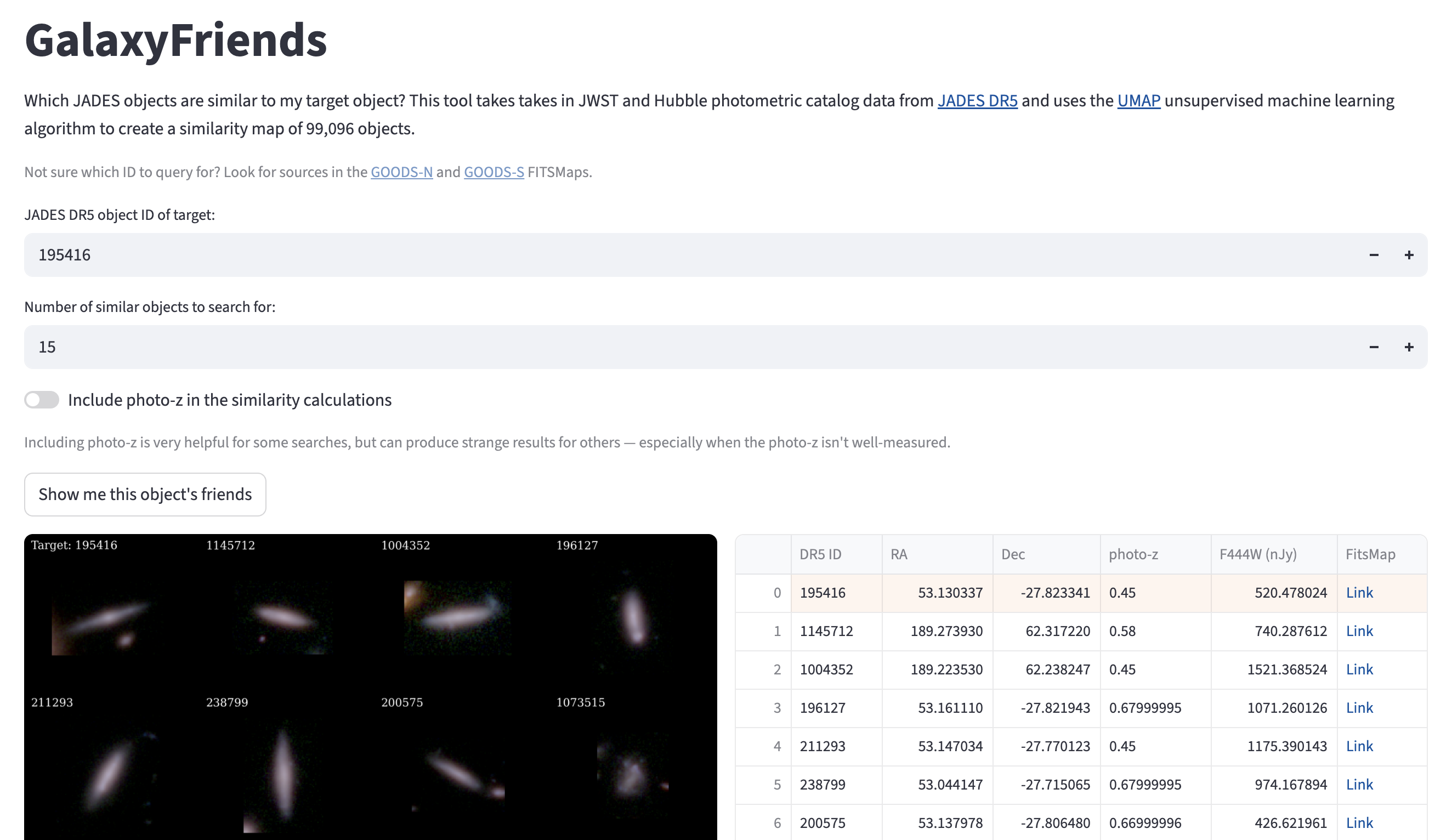}
    \caption{A screenshot of an example GalaxyFriends query for ID 195416. The RGB thumbnails are JWST/NIRCam F444W/F200W/F090W, and the data in the table are from the JADES DR5 photometric catalog. The FitsMap links lead to a viewer that displays imaging, spectroscopy, and photometric data \citep{fitsmap}. This specific query can be accessed at \href{https://mango.ucsc.edu/galaxyfriends/?id=195416&photo-z=false}{https://mango.ucsc.edu/galaxyfriends/?id=195416\&photo-z=false}.}
    \label{fig:galaxyfriends}
\end{figure*}

To make the UMAP embedding space more easily searchable for objects similar to a given target object, we present a publicly-accessible framework called GalaxyFriends \footnote{GalaxyFriends: \href{https://mango.ucsc.edu/galaxyfriends/}{https://mango.ucsc.edu/galaxyfriends/}}. A screenshot of the interface is shown in Figure \ref{fig:galaxyfriends}. Users input the ID number of an object in the JADES DR5 catalog, specify the number $n$ of similar objects that GalaxyFriends should return, and toggle whether or not to use the UMAP embedding that includes photo-z as an input. We efficiently search the embedding for the $n$ nearest neighbors of the requested object by constructing and querying a k-d tree \citep{kdtree}. 

GalaxyFriends returns the IDs of the $n$ nearest neighbors by 3D Euclidean distance to the target in the embedding, as well as their right ascension, declination, photo-$z$, F444W flux, and a link to their JADES FitsMap data viewer \citep{fitsmap}, all in a downloadable table. It also displays RGB thumbnails (JWST/NIRCam F444W/F200W/F090W) of up to 50 of the closest objects in the 3D embedding.

\subsection{Example science cases}

Not only are proximate objects in the embedding visually similar, but they are also scientifically similar. Here, we present several motivating use cases for the UMAP embeddings and GalaxyFriends.

\subsubsection{Mini-quenched galaxies} \label{sec:miniquenched}

Galaxies in the local universe transition slowly from star formation to quiescence, but simulations predict that early galaxies experienced stochastic star formation and temporary “mini-quenching” events \citep{mini_quench_theory_1, mini_quench_theory_2}. Mini-quenched galaxies have an observed specific star-formation rate (sSFR) that falls below the quenching threshold at their redshift: \begin{equation}\label{eqn:quenching}
    sSFR < \frac{0.2}{t_{obs}(z)}
\end{equation} where $t_{obs}(z)$ refers to the cosmic time at redshift $z$ \citep{mini-quenched, more_miniquenched, oasis_ii}. Galaxies that have very reduced but non-zero sSFRs are called lulling systems, and lie $\leq-0.6$ dex below the star-forming main sequence (SFMS) but above the quenching limit \citep{more_miniquenched}. Mini-quenched galaxies typically have no detectable Balmer lines in JWST spectroscopy and lulling galaxies display weak Balmer lines, though the depth of a spectral observation can change the detectability of these lines \citep{more_miniquenched}.

The first mini-quenched galaxy (JADES DR5 ID 110996, $z=7.3$) was found by \citet{mini-quenched} with JWST. This mini-quenched galaxy was initially color-selected as a candidate and was confirmed through spectroscopic follow-up \citep{mini-quenched}. Another (JADES DR5 ID 311155) was identified by \citet{Baker2025}, and a further three mini-quenched galaxies (JADES DR5 IDs 206569, 181834, and 168352) have been identified by \citet{more_miniquenched}.

In order to investigate the utility of GalaxyFriends for recovering known mini-quenched galaxies and identifying new mini-quenched galaxy candidates, we perform a query for Object 110996 with GalaxyFriends\footnote{\href{https://mango.ucsc.edu/galaxyfriends/?id=110996&num-objects=50&photo-z=true}{https://mango.ucsc.edu/galaxyfriends/?id=110996\&num-objects=50\&photo-z=true}}. We then visually inspect the EAZY \citep{eazy} spectral energy distributions (SEDs) on the JADES FitsMap \citep{fitsmap} of its 50 closest friends. Based on this inspection, we have identified two new mini-quenched candidates: JADES DR5 IDs 1015825 and 1004507. We also recover a known mini-quenched candidate, ID 209176. These objects and their redshifts are displayed in Table \ref{tab:miniquenched}.

\begin{table*}[]
\centering
\begin{tabular*}{\textwidth}{@{\extracolsep{\fill}} l|l|l|l}
JADES DR5 ID      & Redshift         & Probable classification                           & In other publications                          \\ \hline\hline
1015825 & $z$ = 7.47       & At least lulling; possibly mini-quenched & Identified as a Balmer break galaxy by      \\
        &                  &                                          & \citet{Kuruvanthodi} \\  & & &  (ID 1181\_38684)                      \\ \hline
1004507 & $z$ = 7.68       & Nearly-MS, lulling, or mini-quenched     &                                             \\ \hline
209176  & photo-$z$ = 7.63 & Lulling or mini-quenched                 & Already identified as a candidate by           \\
        &                  &                              & \citet{trussler_2025} and                   \\
        &                  &                                          & \citet{more_miniquenched}                  
\end{tabular*}
\caption{The two new mini-quenched galaxy candidates identified and one existing candidate recovered by a GalaxyFriends search for friends of Object 110996. Spectroscopic redshifts are from JADES Data Release 4 \citep{jades_overview, Bunker2024, DEugenio2025, Curtis-Lake2026, Scholtz2026} NIRSpec/PRISM spectra fit with pPXF \citep{ppxf}, shown in Appendix Figure \ref{fig:spectra}. Photometric redshift calculations are from \citet{hainline_2024}. Classifications are inferred from spectral and SED analysis described in Section \ref{sec:miniquenched}.}
\label{tab:miniquenched}
\end{table*}

\begin{figure}
    \centering
    \includegraphics[width=\linewidth]{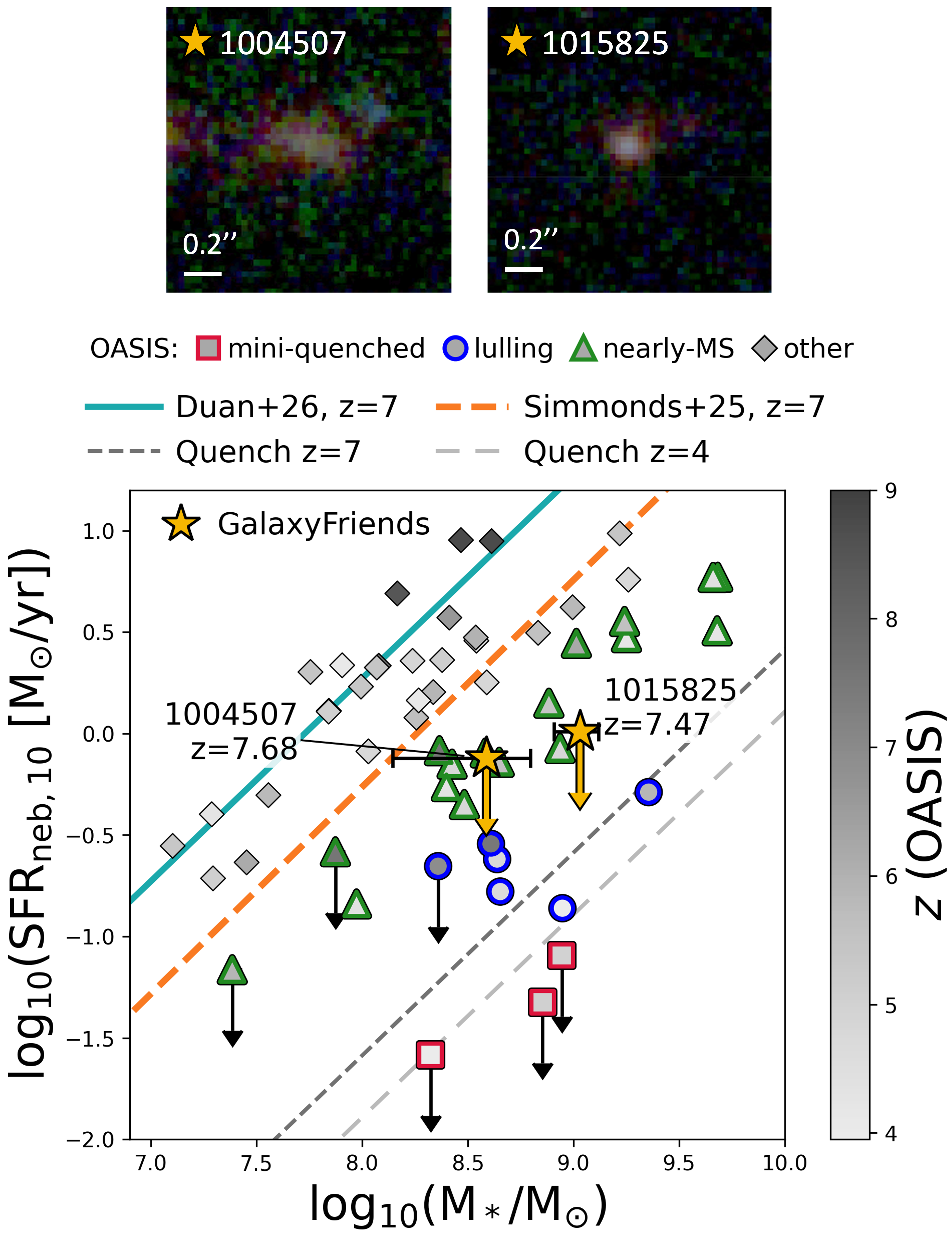}
    \caption{The two mini-quenched galaxy candidates returned by GalaxyFriends that currently have JWST spectral data. Top: JADES RGB 1.5''$\times$1.5'' mosaics (JWST/NIRCam F444W/F200W/F090W). Bottom: The same candidates, overlaid on the SFR-$M_*$ plane with $z > 4$ OASIS I galaxies and their classifications \citep{more_miniquenched}.  The turquoise solid line and orange dashed line are the SFMS relations for $z=7$ from \citet{Duan2026} and \citet{Simmonds2025}, respectively. The grey dashed lines are quenching thresholds for galaxies at $z=7$ (for comparison to the GalaxyFriends candidates) and $z=4$ (for comparison to the lowest-redshift OASIS galaxies), calculated with Equation \ref{eqn:quenching}. For the OASIS sources, galaxies were defined by \citet{more_miniquenched} as mini-quenched (red squares) if their nebular SFR lies below their redshift-dependent quenching threshold. Galaxies were defined as lulling (blue circles) if they were $\leq-0.6$ dex below the \citet{Simmonds2025} MS, but above the quenching threshold. Galaxies were nearly-main-sequence (nearly-MS, green triangles) if they were $< -0.6$ dex below the \citet{Simmonds2025} MS. All other galaxies are marked with grey diamonds. Arrows indicate $3\sigma$ upper limits.}
    \label{fig:mini-quenched-tobias}
\end{figure}

Object 1015825 ($z=7.47$) has already been independently spectroscopically identified as a Balmer break galaxy by \citet{Kuruvanthodi}. Further analysis of its NIRSpec/PRISM spectra from JADES Data Release 4 \citep[DR4, ][]{jades_overview, Bunker2024, DEugenio2025, Curtis-Lake2026, Scholtz2026} and G395M spectra from Assembly of Ultradeep Rest-optical Observations Revealing Astrophysics \citep[AURORA, ][]{Shapley2025} with the OASIS pipeline \citep{more_miniquenched, oasis_ii} also reveals that this galaxy is at least a lulling galaxy, and may be a mini-quenched galaxy. Object 1015825 is located $\leq-0.8$ dex below the \citet{Simmonds2025} star-forming main sequence (SFMS) at its redshift ($\leq-1.4$ dex below the \citealt{Duan2026} SFMS) in the SFR-$M_*$ plane shown in Figure \ref{fig:mini-quenched-tobias}, though its $3\sigma$ upper limit still lies above the quenching threshold in Equation \ref{eqn:quenching}. The $SFR_{neb,10}$ in Figure \ref{fig:mini-quenched-tobias} was calculated from H$\beta$ (H$\alpha$ is outside PRISM's range at $z > 7.1$) and dust-corrected with the stellar $E(B-V)$ from pPXF as in \citet{more_miniquenched}. For Object 1015825, we show the $3\sigma$ upper limit from the deep AURORA G395M spectrum, in which H$\beta$ is not detected. Deeper spectroscopic data is needed to distinguish whether this object is mini-quenched or only lulling. The spectra of Object 1015825 are displayed in Appendix Figure \ref{fig:spectra}.

Object 1004507 ($z=7.68$) was not identified by other publications but does have an existing JADES DR4 PRISM spectrum (displayed in Appendix Figure \ref{fig:spectra}). This spectrum is shallow (2.6 hours of exposure time), so its redshift based on the Ly$\alpha$ break is tentative and only loose constraints can be placed on its SFR in Figure \ref{fig:mini-quenched-tobias} ($3\sigma$ upper limit from H$\beta$). It lies $\leq -0.5$ dex below the \citet{Simmonds2025} SFMS and therefore could be nearly-main-sequence, lulling, or mini-quenched. Deeper spectra are needed to place a better constraint on its classification.

Object 209176 does not have JWST spectra available, but was independently included in the color selection of mini-quenched galaxy candidates presented in \citet{trussler_2025}, as well as the photometric selection of mini-quenched galaxy candidates in \citet{more_miniquenched}. We fit this object's photometry with \texttt{Bagpipes} \citep{bagpipes} by adopting a non-parametric star-formation history \citep{leja_2019} with the \citet{Tacchella_2022} bursty--continuity prior. From this fit, we infer the $[O III]$ and $H\beta$ equivalent width to be 16 $\AA$, indicating very weak line emission, which is compatible with a lulling or even mini-quenched system. The median inferred $H\alpha$ equivalent width is higher at 78 $\AA$, but this is based off of an extrapolation, since $H\alpha$ falls out of the NIRCam wavelength range at this redshift. 

To further validate this mini-quenched candidate, we probe the star-formation history of Object 209176 in more detail using the \texttt{Prospector}-inferred \citep{prospector} physical properties provided by the JADES DR5 stellar population catalogs \citep{Duan2026}. A full description of this SED modeling is detailed in Section 3 of \cite{Duan2026}. We highlight that they model SFHs by using a non-parametric framework and adopting a physically-motivated prior that assumes galaxies evolve along the empirically observed SFMS, reflecting the expected stellar mass assembly within the hierarchical paradigm of DM halo growth. \cite{Duan2026} show that modeling SFHs with this prior both prevents spurious high-mass and low-SFR solutions brought about by scatter in the fitting procedure when using uninformative priors and provides robust evidence for true quiescent solutions, as a quiescent SFH would be preferable over the prior expectation only when strongly indicated by the data. 

\begin{figure}
    \centering
    \includegraphics[width=\linewidth]{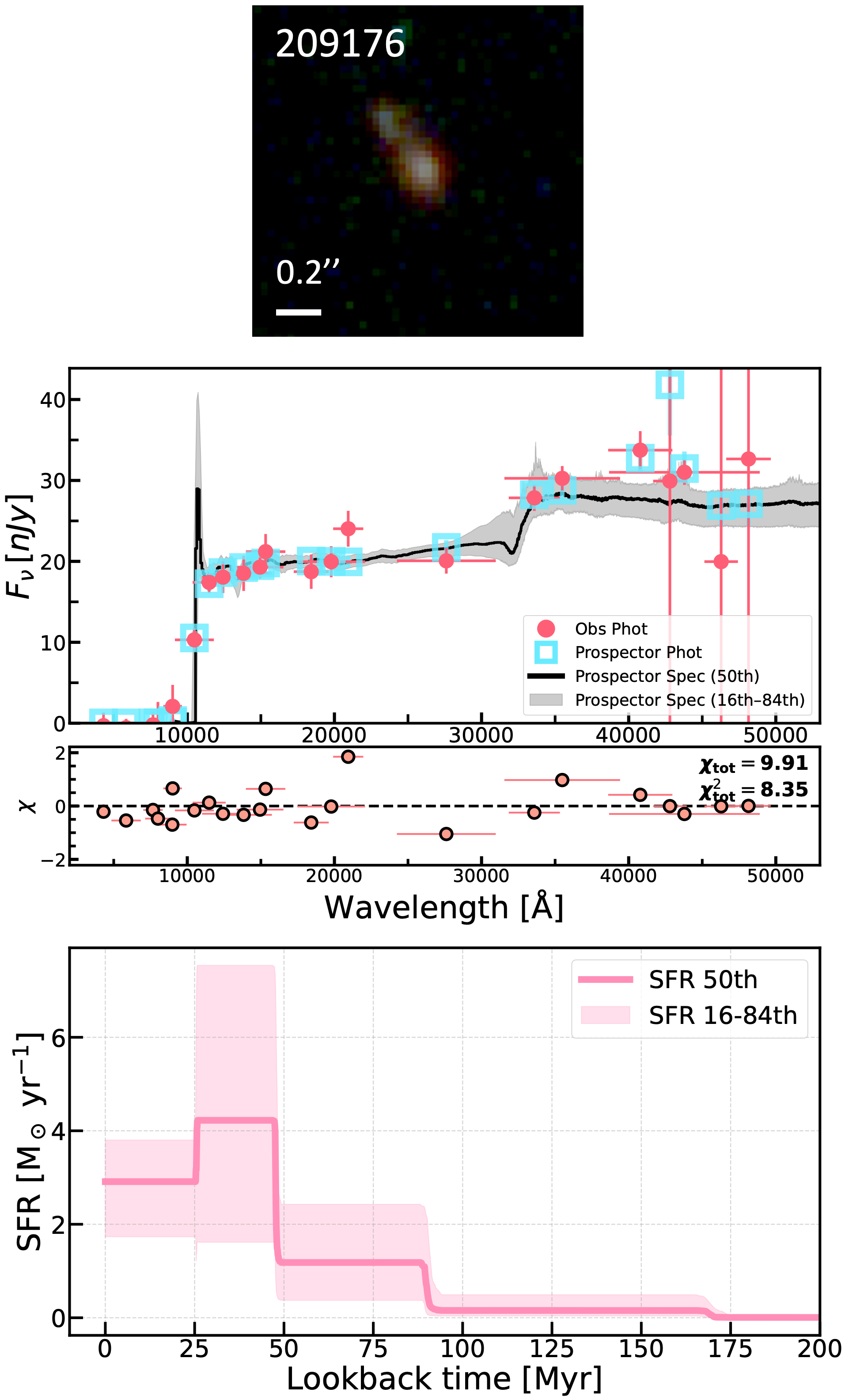}
    \caption{Visualization of the JADES DR5 \citep{prospector} SED fit to Object 209176's JWST/NIRCam and HST/ACS JADES DR5 photometry provided by the stellar population catalogs of \cite{Duan2026}. Top: 1.5$^{\prime\prime}$ RGB (JWST/NIRCam F444W/F200W/F090W) cutout of JADES DR5 ID 209176. Middle: the median posterior \texttt{Prospector} model spectrum (black line) and photometry (blue squares), with the gray shaded region reflecting the 16-84th percentiles of the spread in the posterior spectra. Bottom: The \texttt{Prospector}-inferred SFH which shows the recent decline in star-formation, providing further evidence that this galaxy may be a mini-quenched candidate.}
    \label{fig:miniquenched-sed}
\end{figure}

In Figure \ref{fig:miniquenched-sed}, we show the JADES DR5 SED fit to Object 209176's JADES DR5 photometry, presenting the RGB cutout in the top panel, the fitted model spectrum and photometry in the middle panel, and the inferred SFH in the bottom panel. The SFH shows a decline toward recent lookback times, indicating that the galaxy is likely experiencing a mini-quenching phase. 

These mini-quenched galaxy candidates demonstrate that a UMAP-based search can efficiently use photometric catalog data to select high-quality candidates for spectroscopic follow-up.

\subsubsection{Little Red Dots (LRDs) and brown dwarfs} \label{sec:lrds}

LRDs are high-redshift, compact objects discovered by JWST \citep{lrds} that display a wide range of characteristics. Some have extended emission in deep data \citep{lrd_extended}, some show evidence for active galactic nuclei (AGN, \citealt{lrd_agn}), and some have complex UV morphology \citep{rinaldiNotJustADot2025}. As shown by \citet{rinaldiWayWeTally2026}, LRDs display a broad range of characteristics and selection strategies must be made sufficiently flexible to capture this full range or risk recovering only a small fraction of the full population. 

\begin{figure}
    \centering
    \includegraphics[width=\linewidth]{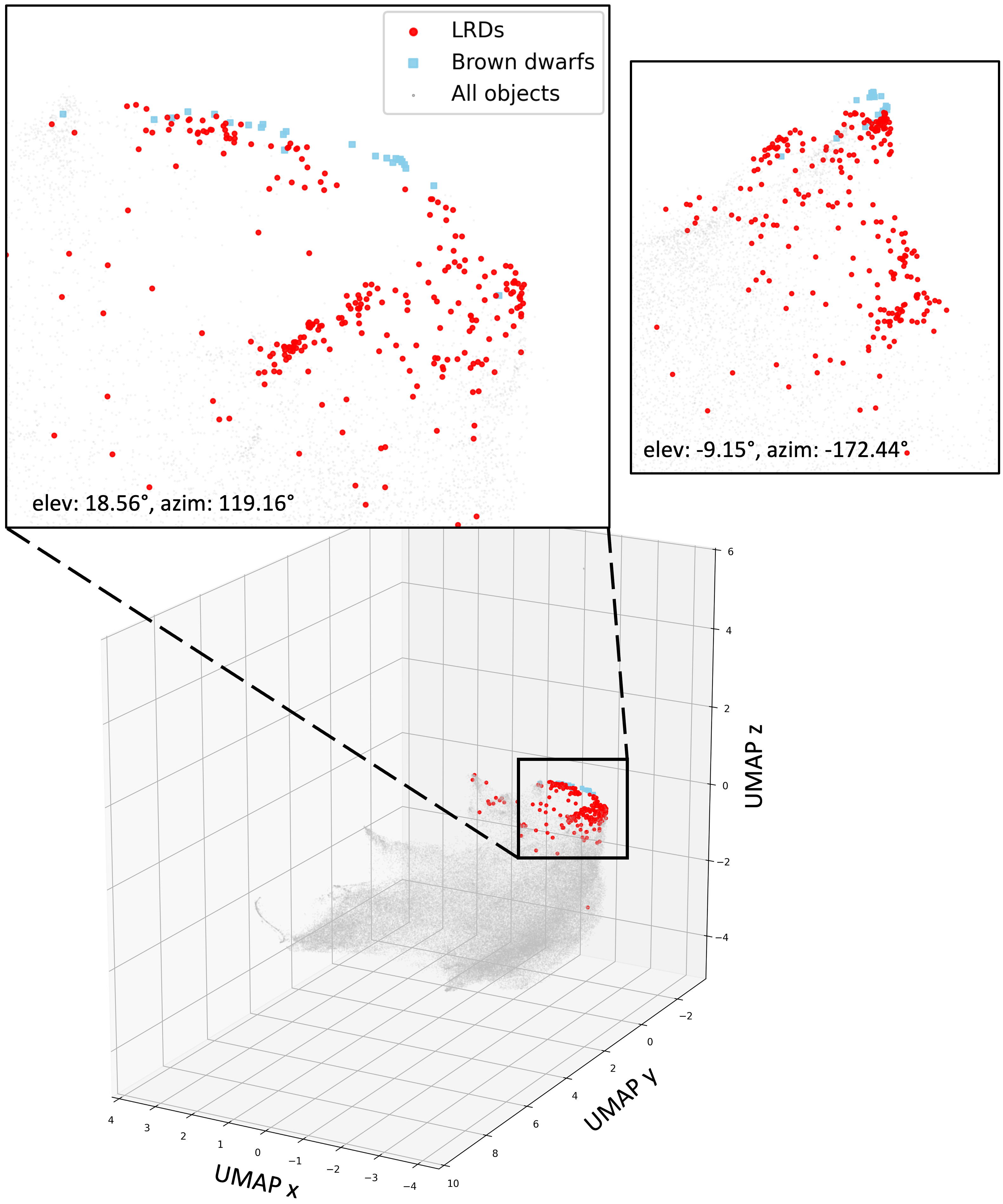}
    \caption{The 271 LRDs from \citet{rinaldiWayWeTally2026} and 25 brown dwarf candidates from \citet{brown_dwarfs} that are in our sample, highlighted on our non-photo-$z$ embedding in red and blue, respectively. The brown dwarfs are largely isolated into one filament alongside the v-shaped LRD cluster. The left pullout image shows the same 2D project as the full UMAP displayed at the bottom of the figure. The right close-up image shows the same UMAP area, but at a different viewing angle. Camera angles for both zoomed-in views are written in the figure.}
    \label{fig:lrds_brown_dwarfs}
\end{figure}

On our non-photo-$z$ UMAP embedding in Figure \ref{fig:lrds_brown_dwarfs}, we highlight the positions of the 271 LRDs from the expansive sample of 412 LRDs by \citet{rinaldiWayWeTally2026} that are included in our dataset. We find that with the exception of 28 LRDs, they all cluster in the vicinity of the same two-pronged filament. This recovery shows that the UMAP framework is able to place scientifically-similar objects near each other in the low-dimensional embedding, and many of these objects will be returned by GalaxyFriends queries for known LRDs. As seen in Figure \ref{fig:lrds_brown_dwarfs}, the similarity map is even able to separate LRDs from 25 brown dwarf candidates from \citet{brown_dwarfs}, which have similar colors and can traditionally be difficult to differentiate \citep{Hainline2025}. Note that we chose not to use the photo-$z$ embedding here, as brown dwarfs are not well-described by photo-$z$ estimates derived from galaxy SED templates.

\begin{figure*}
    \centering
    \includegraphics[width=\linewidth]{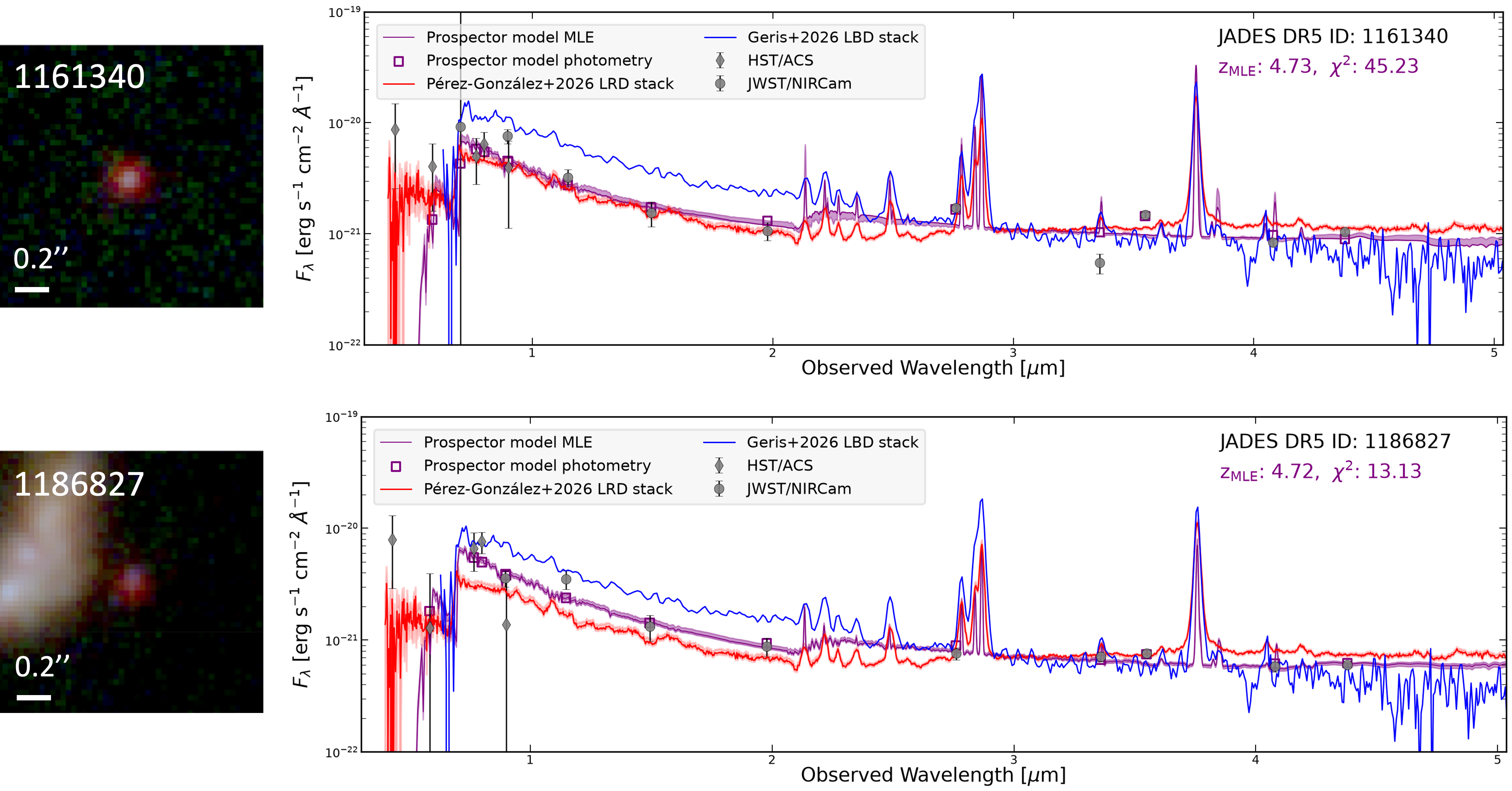}
    \caption{The two new LRD candidates identified with GalaxyFriends. Left: 1.5$^{\prime\prime}$ JADES RGB cutouts (JWST/NIRCam F444W/F200W/F090W). Right: SEDs fit to JWST/NIRCam and HST/ACS photometry using Prospector \citep{prospector}, shown in purple. For Object 1186827, the bluest (leftmost) HST/ACS points are likely higher due to residual emission from the object's brighter photo-$z=3.46$ neighbor. Overlaid are the \citet{PerezGonzalez2026} LRD stack spectrum in red and the \citet{Geris2026} LBD stack spectrum in blue, scaled to match the SED fluxes at $3 \mu m$. Both LRD candidate SEDs lie in between the LRD and LBD stack spectra.}
    \label{fig:new_lrds}
\end{figure*}

Through the GalaxyFriends interface, our UMAP embeddings even allow citizen scientists to find new LRDs. By querying GalaxyFriends for an existing LRD\footnote{\href{https://mango.ucsc.edu/galaxyfriends/?id=154958&num-objects=50&photo-z=true}{https://mango.ucsc.edu/galaxyfriends/?id=154958\&num-objects=50\&photo-z=true}}, a high school intern was able to identify IDs 1161340 and 1186827 as new LRD candidates. RGB cutouts of these candidates are shown shown in the leftmost panels of Figure \ref{fig:new_lrds}.

To investigate these new LRD candidates, we independently fit SED models to the JADES DR5 photometry of these sources using \texttt{Prospector}, making use of all available HST/ACS and JWST/NIRCam data. We allow the redshift to vary and infer the stellar mass, dust, metallicity, and parameters describing the star-formation history. Specifically, we fit a flexible \citep[non-parametric;][]{leja_2019} SFH with five age bins, assuming a flat prior on the SFH while allowing for starbursts, following the bursty-continuity prior of \cite{Tacchella_2022}. In the right-hand side of Figure \ref{fig:new_lrds}, we show the maximum-likelihood estimate (MLE) SED with the purple line, and the spread of posterior samples within $1\sigma$ of the MLE by the purple shaded region.

In Figure \ref{fig:new_lrds}, we also overplot a stack of confirmed LRD spectra from \citet{PerezGonzalez2026} and a stack of confirmed Little Blue Dot \citep[LBD, ][]{Brazzini2026A&A...713A.332B, MadauMaiolino2026A&A...714A.276M, Asada2026arXiv260110573A} spectra from \citet{Geris2026} in order to compare them with the LRD candidate SEDs. We find that the candidate SEDs lie between the LRD and LBD spectra stack, and tend closer to the LRD spectra, particularly on the blue end. Spectroscopic follow-up of these candidates would be necessary to determine if they are truly LRDs, LBDs, or some new intermediate population. 

These two LRD candidates were not included in \citet{rinaldiWayWeTally2026}'s extensive LRD list. \citet{rinaldiWayWeTally2026} likely missed Object 1161340 because the nearby bright galaxy seen in Figure \ref{fig:new_lrds} artificially inflated its effective radius measurement to above their 0.06$^{\prime\prime}$ limit. However, these LRDs were still identified through GalaxyFriends.

\subsubsection{Star-galaxy separation} \label{sec:star-galaxy}

\begin{figure}
    \centering
    \includegraphics[width=0.91\linewidth]{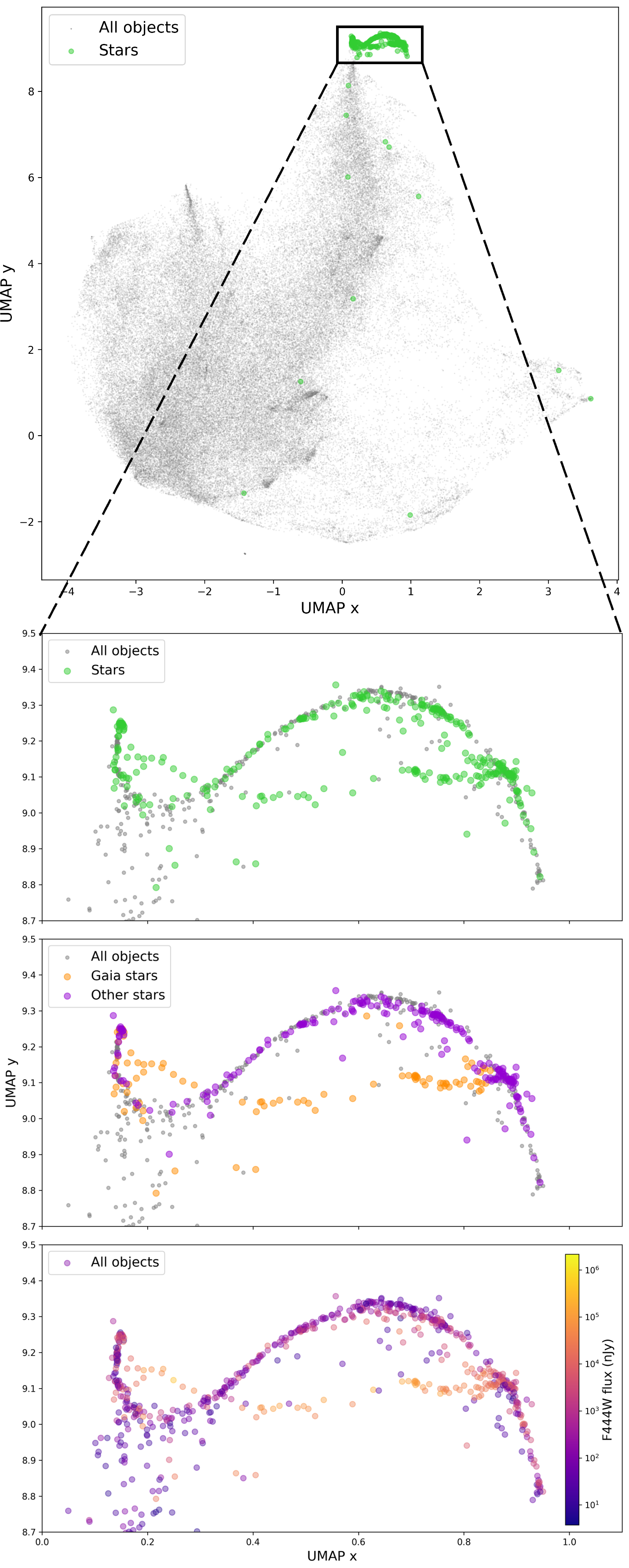}
    \caption{Stars (via \textit{Gaia}, \citet{starsHubbleDeepField}, and visual selection from M. J. Rieke et al. (in prep.) and K. N. Hainline et al. (in prep.)) in a 2D projection of our non-photo-$z$ UMAP embedding. The three zoom-in panels show a closer view of the star filaments. The second zoom-in panel shows that \textit{Gaia}-identified stars are generally in the bottom filament, likely because the \textit{Gaia} stars are orders of magnitude brighter than the other stars and are also saturated in the catalog data. The bottom panel shows the UMAP points colored by F444W flux.}
    \label{fig:star-galaxy}
\end{figure}

In both the with-photo-$z$ and non-photo-$z$ embeddings, the majority of stars are located in two joined filaments. On the non-photo-$z$ embedding in Figure \ref{fig:star-galaxy}, we highlight 305 known stars identified from \textit{Gaia} \citep{gaia}, \citet{starsHubbleDeepField}, and via visual selection via M. J. Rieke et al. (in prep.) and K. N. Hainline et al. (in prep.). In the zoomed-in region of Figure \ref{fig:star-galaxy}, we show that we recover 96\% of the known star sample. It also contains 371 objects that are not confirmed stars, but do visually appear star-like from their images. Future investigations are required to determine if these 371 objects are truly stars. If yes, this UMAP-based analysis could be an efficient way to identify and separate stars from galaxies in a photometric catalog.

Of the 12 known stars that are not located in the zoomed-in region in Figure \ref{fig:star-galaxy}, 5 (IDs 1205077, 194657, 289156, 1191937, and 1124770) are stars directly in front of a background galaxy. It is likely that photometric  measurements of those IDs were heavily influenced by the background galaxies, causing them to be located far from the star filaments in the UMAP embedding.

The two star filaments are split by the brightness of the stars: bright stars are in the top filament, and dimmer stars are in the bottom filament, as seen in the bottom two panels of Figure \ref{fig:star-galaxy}. \textit{Gaia}'s limiting magnitude is G = 20.7 mag \citep{gaia}, and so nearly all \textit{Gaia}-identified stars are in the bright filament. Nearly all of the stars in the bright filament are also saturated in JADES DR5 catalog data, which is likely why they were separated into a different embedding filament than the dimmer stars. Note that we define an object to be saturated if it has any flagged (bad) pixels and also has a F090W flux of $> 10^4$ nJy.

\subsection{Analyzing the embeddings}

\begin{figure*}
    \centering
    \includegraphics[width=\linewidth]{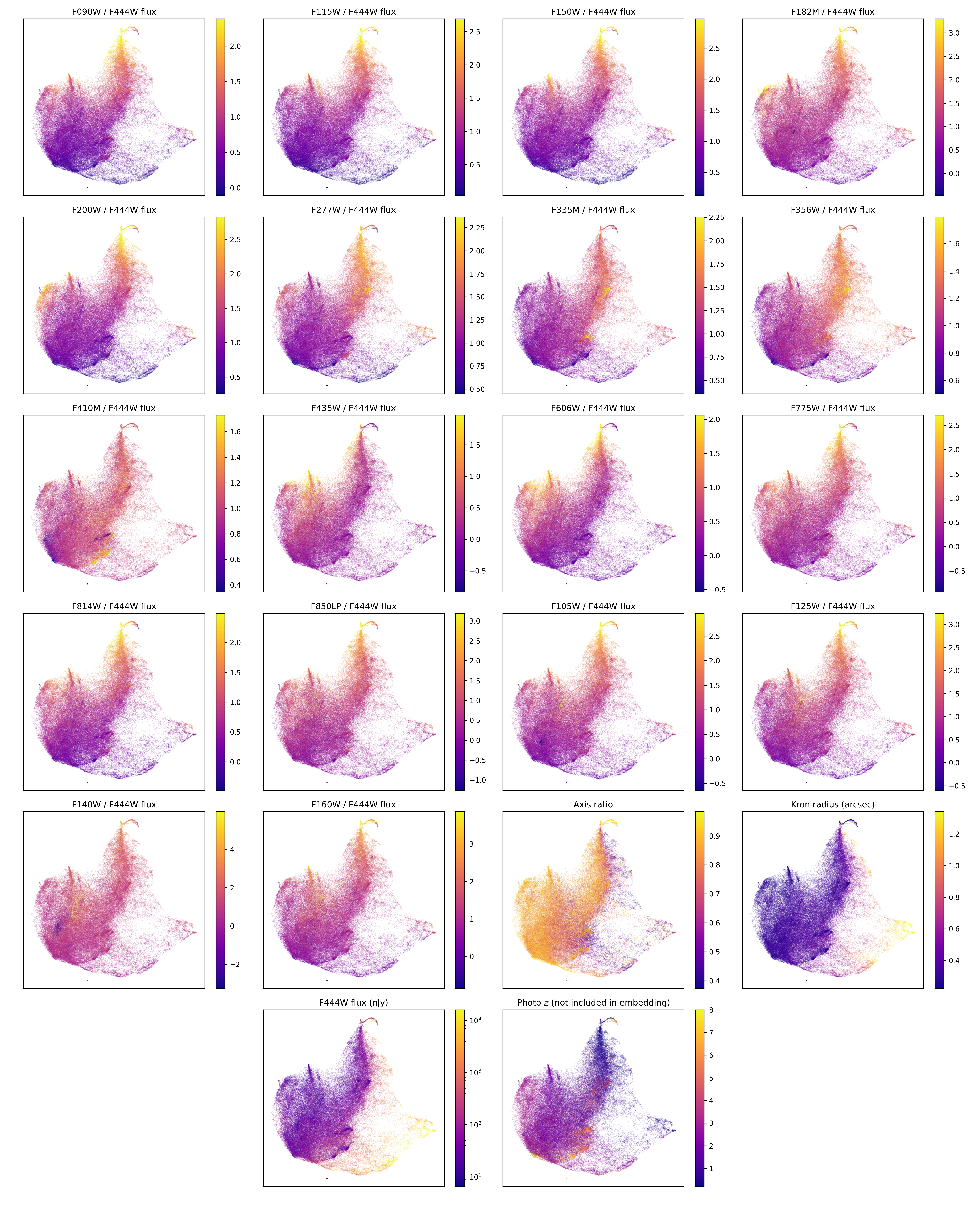}
    \caption{2D projections of the non-photo-$z$ UMAP embedding, colored by each of the input data columns (18 JWST and Hubble fluxes scaled by F444W flux, axis ratio, Kron radius, and unscaled F444W flux) to show how they vary over the embedding space. The data points are colored by their photo-$z$, though it was not included when creating this embedding. Colorbars have been clipped to display the 1\% to 99\% percentiles range of each data column.}
    \label{fig:scatter_mosaic}
\end{figure*}

To gain some understanding of how the input data translated to the UMAP embedding dimensions, we color the non-photo-$z$ embedding by the value of each UMAP input column in Figure \ref{fig:scatter_mosaic}. 

Kron radius and unscaled F444W flux both exhibit smooth trends in roughly the same direction within the embedding, which is as expected, since objects that appear larger on-sky are generally also brighter. Axis ratio displays a rougher gradient along the opposite direction to F444W flux in the embedding. This general trend is to be expected, as the faintest objects are less likely to have visible extended features and will appear more PSF-like (closer to an axis ratio of 1). All of the flux ratio subplots display at least a slight overall gradient, but many of them also display patchy clusters of especially particularly high fluxes (shown in yellow) or low fluxes (shown in blue) compared to F444W. In particular, the F182M / F444WM, F335M / F444WM, and F410M / F444WM subplots show very visible examples of these clusters. This behavior may be indicative of certain emission or absorption lines. \citet{johnson_2026} noted that during the JADES survey, medium-band F335M and F410M filters were extremely helpful for identifying strong rest-optical emission lines that are common in $z>3$ galaxies. Alternatively, these clusters could instead relate to some data quality issue in those filters. Further investigation is required to determine their cause.

While photo-$z$ was not included in the embedding displayed in Figure \ref{fig:scatter_mosaic}, we still display photo-$z$ as the color bar on this embedding in order to probe whether the UMAP was able to infer the redshift information despite it not being explicitly provided. We do find a general gradient in photo-$z$ across the embedding. The embedding also displays certain clusters of objects that have a higher photo-$z$ than the objects surrounding those clusters. Notably, this includes a small sliver at the bottom of the embedding that houses many LRDs (see Section \ref{sec:lrds} for more information on LRDs in the embedding).

We note that while Figure \ref{fig:scatter_mosaic} only shows one 2D view of a 3D embedding, we did explore other 2D views and verified that they all display the same general trends.

\section{Discussion and Conclusions} \label{sec:discussion} 

We have shown that GalaxyFriends is effective at efficiently finding candidates of rare objects for further spectroscopic follow up, without the need for creating tailored selection criteria. With an efficient query, it is possible to find LRD candidates, mini-quenched galaxy candidates, and presumably any other object that exists in the embedding.

Note that GalaxyFriends's nearest-neighbor search assumes that the most scientifically-similar objects to a target object would be located in a spherical region around the target in the UMAP embedding. However, we have shown that this assumption is not true several times in this paper. In Figure \ref{fig:lrds_brown_dwarfs}, the LRDs are in a v-shaped filament, and in that same figure, the brown dwarf candidates occupy a thin elongated filament. In Figure \ref{fig:star-galaxy}, the stars live in a loop in the embedding. As such, results from GalaxyFriends are best used when considered in conjunction with the distributions present in the UMAP embeddings.

\subsection{Other possible input data configurations}

We did attempt several different input data configurations for our UMAP embeddings before settling on the current realization. Of those explorations, the most notable were using a F444W flux floor of 20 nJy instead of an SNR cut, and including curve-of-growth data in the embedding.

Using a 20 nJy F444W flux floor removed many of the noisiest objects from our dataset. However, it also removed many interesting objects from our dataset, such as brown dwarfs and LRDs. In order to preserve our goal of allowing users to find rare and interesting objects, but also to avoid cluttering the embedding with low-quality data, we instead enacted a cut of SNR $\geq$ 5 in F444W.

The curve-of-growth of an object measures the brightness profile of an object as a function of radius. The JADES DR5 photometric catalog does provide this information for each filter, and we experimented with including curve of growth measurements in our UMAP, but ultimately found that this only confused the latent space and worsened associations between known similar objects. The one exception to this was that including F444W curves-of-growth did allow UMAP to isolate stars into a separate island in the embedding. Without any curves of growth, the stars in our embeddings are in a distinct arm connected to the rest of the dataset.

We also briefly explored including just 7 photometric filters of information in our UMAP input data (rather than the current 19), as the future \textit{Roman} High-Latitude Wide-Area Survey will only take photometric observations in 7 filters \citep{roman_survey}. Initial explorations indicated that such a UMAP embedding would still be able to group scientifically similar objects together, though it would be less effective due to the coarser wavelength coverage. We leave a more thorough investigation into this question for future work.

Finally, we note that any UMAP embedding created from a photometric catalog will be impacted by the chosen input data. In this paper, we choose to use unconvolved Kron fluxes, but using PSF-convolved Kron fluxes may also have produced a satisfactory result. There is no fiducial selection method for UMAP input columns.

\subsection{Impacts of data curation}

Our data curation (detailed in Section \ref{sec:curation}) does have an impact on the UMAP embeddings. We initially included high-flagged flux measurements in our UMAP input dataset instead of interpolating those measurements, and this led to large negative fluxes being included in that input dataset. UMAP successfully isolated these bad data by putting those objects in a group of islands isolated from the rest of the embedding, therefore avoiding contaminating the rest of the embedding.

In order to properly reincorporate these objects back into the main body of the embedding, we calculated a new interpolated flux for any objects that had a flagged pixel number that was $>25\%$ of their bounding box pixels plus a 10-pixel border. This did successfully reincorporate those objects; however, some negative fluxes on the order of -$10^3$ nJy remain in our input dataset because this high-flag threshold is too permissive for tiny objects (where the 10-pixel border overwhelms the pixel size of the object itself). 

Applying this UMAP-based similarity search framework on other photometric catalogs will require accounting for the unique quirks and data flags present in those catalogs. A large benefit of the UMAP framework is that it can visibly isolate data quality issues that have not been dealt with, allowing them to be either (1) addressed and taken care of, or (2) easily ignored. Such a visualization of data quality issues is not possible in the original high-dimensional input dataset.

\subsection{Loss of information from the original high-dimensional space}

Reducing 21 (or 22, with photo-$z$) dimensions of data down into a three-dimensional latent space necessarily forces the loss of some information from the original space. As such, we found that performing a nearest-neighbor search in the UMAP embedding does not produce better results than doing the same nearest-neighbor search in our original high-dimensional data space --- the same candidates can generally be recovered. It is also possible that the data curation we performed in Section \ref{sec:curation} was ``too effective" and caused us to remove noisy values that the UMAP dimensionality reduction algorithm would have anyways reduced away. Further investigations are required to determine if this is the case.

Regardless, using the UMAP embedding does allow us to easily identify data defects and artifacts, and to see shapes and distances of outlying clusters and filaments in the latent space, which is not possible in high-dimensional spaces. Anything that requires visual analysis of the entire dataset must be scaled down to 2D or 3D to be visually interpretable. 

\subsection{Comparison to existing literature}

\citet{delaVega2025} uses UMAP to reduce 43,926 sources from JADES DR3 in order to identify quiescent galaxies at $3 < z < 6$. However, they do not use their UMAP embedding as a tool for general object identification.

\citet{ginolfiUnsupervisedSelectionCharacterisation2026} uses UMAP to reduce $\sim242,000$ sources from ASTRODEEP-JWST into a two-dimensional embedding for the purposes of identifying LRDs without conventional color cuts. That work uses an input catalog with an effective redshift ceiling of $z \lesssim 8$ due to their SNR requirements. Our UMAP dataset only requires SNR $\geq 5$ in F444W, and the largest spectroscopic redshift in our sample is at $z=14.18$ \citep[JADES-GS-z14-0,][]{2024Natur.633..318C, 2025A&A...696A..87C, 2025ApJ...988...19S}. \citet{ginolfiUnsupervisedSelectionCharacterisation2026} touches on using their embedding as a tool for general object discovery but leaves an in-depth exploration of that idea to future work.

\citet{JianiLearningJWSTFoundation2026} presents a self-supervised foundation model for object recovery in JADES DR5. They use UMAP to reduce the 256-dimensional output of their model into 2D space; however, their actual analysis is performed through the foundation model and UMAP was only used for visualization. In our work, we are able to perform object recovery with just the use of UMAP, which only required minutes to create an embedding. In contrast, foundation models often take hundreds to thousands of hours on high-performance GPUs \citep[e.g., ][]{Parker2024, UniverseTBD2025}. Our efficient workflow can be easily adapted to a new future dataset.

\section{Summary} \label{sec:summary}

Current and upcoming photometric telescope surveys will provide astronomers with a wealth of data that will undoubtedly contain rare and interesting new objects. However, finding more examples of rare types of objects becomes more difficult with increasing catalog size, especially when you only have few known candidates. 

We use an unsupervised machine learning algorithm called UMAP to take in flux, color, size, shape, and optional photo-$z$ measurements from the JADES DR5 catalog and reduce this multidimensional dataset down into a 3D embedding. In this latent space, objects that are close to each other are scientifically similar to each other. 

We present GalaxyFriends, a publicly-accessible framework that allows users to query the two versions of our embedding (with and without photo-$z$ as an input column) for ``friends" of their desired target object. This framework and the UMAP embedding have myriad science use cases. In this paper, we use it to find new mini-quenched galaxy candidates and recover a known candidate, to identify two new LRD candidates, and to separate stars and galaxies in JADES DR5. This UMAP-based similarity search framework allows users to efficiently identify rare (or any) object candidates for spectroscopic follow-up, without needing to create science-case-specific selection criteria.

This framework only relies on commonly-measured flux and shape measurements and can easily be applied to photometric catalogs from upcoming surveys, such as LSST and \textit{Roman}. If applied to these future surveys, it would allow us to efficiently leverage this deluge of data to find more examples of rare and interesting objects.

\section{Software and third party data repository citations} \label{sec:cite}

The UMAP input dataset and embeddings are made available for download at \href{https://doi.org/10.5281/zenodo.24986362}{https://doi.org/10.5281/zenodo.24986362}. The GalaxyFriends framework is available for use at \href{https://mango.ucsc.edu/galaxyfriends/}{https://mango.ucsc.edu/galaxyfriends/}.

The JADES DR5 data used in this paper can be found in MAST: \dataset[10.17909/8tdj-8n28]{http://dx.doi.org/10.17909/8tdj-8n28}.

\facilities{JWST(NIRCam and MIRI), HST(ACS and WFC3)}

\software{astropy \citep{Astropy2013, Astropy2018, Astropy2022}, Bokeh \citep{bokeh}, FitsMap \citep{fitsmap}, matplotlib \citep{matplotlib}, NumPy \citep{numpy}, pandas \citep{pandas}, pPXF \citep{ppxf}, Prospector \citep{prospector}, scikit-learn \citep{scikitlearn}, scipy \citep{scipy}, UMAP \citep{UMAP}}

\begin{acknowledgments}
AU acknowledges that this material is based upon work supported by the National Science Foundation Graduate
Research Fellowship Program under Grant No. 2240310. Any opinions, findings, and conclusions or recommendations expressed in this material are those of the
author(s) and do not necessarily reflect the views of the National Science Foundation. 
BER acknowledges support as a Distinguished Visitor at the Institute of Astronomy at the University of Cambridge. This material is based upon work supported by the National Science Foundation under Astronomy and Astrophysics Grant Number 2307158.
TJL gratefully acknowledges support from the Swiss National Science Foundation through a SNSF Mobility Fellowship and from the NASA/JWST Program OASIS (PID \#5997).
QD acknowledges support from a PhD studentship awarded by Trinity College, University of Cambridge.
JAAT acknowledges support from the Simons Foundation and JWST programs 2959 and 3215. Support for programs 2959 and 3215 was provided by NASA through a grant from the Space Telescope Science Institute, which is operated by the Association of Universities for Research in Astronomy, Inc., under NASA contract NAS 5-03127.
ECY conducted this research under the auspices of the Scholar Immersion Program (SIP) at UCSC.
SG is supported by a Woolf Fisher Scholarship from the Woolf Fisher Trust of New Zealand and Cambridge Commonwealth and European Trust.
AJB acknowledges funding from the ``FirstGalaxies" Advanced Grant from the European Research Council (ERC) under the European Union's Horizon 2000 research and innovation program (Grant agreement No. 789056).
CC acknowledges support from the JWST/NIRCam Science Team contract to the University of Arizona, NAS5-02105, and JWST Programs 3215 and 5015.
ZJ and CNAW acknowledge support by the JWST/NIRCam contract to the University of Arizona, NAS5-02105.
RM acknowledges support by the Science and Technology Facilities Council (STFC), by the ERC through Advanced Grant 695671 “QUENCH”, and by the UKRI Frontier Research grant RISEandFALL. RM also acknowledges funding from a research professorship from the Royal Society.
PR acknowledges support from the University of Texas at Austin Cosmic Frontier Center.
ST acknowledges support by the Royal Society Research Grant G125142.
The research of CCW is supported by NOIRLab, which is managed by the Association of Universities for Research in Astronomy (AURA) under a cooperative agreement with the National Science Foundation. 

We acknowledge use of the \texttt{lux} supercomputer at UC Santa Cruz, funded by NSF MRI grant AST 1828315.

This work is based on observations made with the NASA/ESA/CSA James Webb Space Telescope. The data were obtained from the Mikulski Archive for Space Telescopes at the Space Telescope Science Institute, which is operated by the Association of Universities for Research in Astronomy, Inc., under NASA contract NAS 5-03127 for JWST.

JADES DR5 includes NIRCam data from JWST programs 1176, 1180, 1181, 1210, 1264, 1283, 1286, 1287, 1895, 1963, 2079, 2198, 2514, 2516, 2674, 3215, 3577, 3990, 4540, 4762, 5398, 5997, 6434, 6511, and 6541.

JADES DR5 includes MIRI data from JWST programs 1180, 1181, and 1207.

The authors acknowledge the teams of programs 1895, 1963, 2079, 2514, 3215, 3577, 3990, 6434, and 6541 for developing their observing program with a zero-exclusive-access period.

This work has made use of data from the European Space Agency (ESA) mission
{\it Gaia} (\url{https://www.cosmos.esa.int/gaia}), processed by the {\it Gaia}
Data Processing and Analysis Consortium (DPAC,
\url{https://www.cosmos.esa.int/web/gaia/dpac/consortium}). Funding for the DPAC
has been provided by national institutions, in particular the institutions
participating in the {\it Gaia} Multilateral Agreement.

\textit{AI/GenAI/LLM Disclosure:} Gemini 3.5 Flash (via Google AI Overview search results) was used to assist with the generation of the Python script used to arrange the RGB cutouts in Figure \ref{fig:pullout_figure}. Any and all code resulting from AI assistance was verified by the authors. AI tools were not used to perform any analysis, generate any figures, or write any text in this paper. The authors assume all responsibility for this manuscript and the scientific results therein.

\end{acknowledgments}

\appendix

\section{UMAP} \label{sec:umap}

UMAP \citep{UMAP} is an unsupervised machine learning algorithm that can reduce a high-dimensional dataset into a lower-dimensional embedding by learning the nonlinear shape of a high-dimensional manifold and preserving those relationships in a low-dimensional space. Here we provide a summary of \citet{UMAP} to illustrate how UMAP is able to reduce high-dimensional data into lower-dimensional embeddings.

\subsection{Algorithm}

UMAP assumes that the original dataset is distributed on some manifold such that the data is uniformly distributed on it. In order to learn how the data points are organized with respect to each other, the algorithm constructs a weighted graph of the dataset. 
When determining the connectivity of this graph, using a uniform search radius is not informative, as choosing this radius depends on the shape of the manifold that the data is distributed on. For example, in 3D space, distances between points on a plane must be calculated using a different formula compared to distances between points on a sphere. Since UMAP does not know what shape of manifold the input data lies on, the UMAP algorithm instead probes the connectivity of each point by giving each point in the graph an edge to its $k$-nearest neighbors, where $k$ is the number of neighbors. The value of $k$ that the algorithm uses is set by the user-defined hyperparameter \texttt{n\_neighbors}. A small $k$ more accurately captures local structure in the dataset, while a large $k$ better captures global structure. Therefore, rather than probing a sphere of constant distance radius, this method works as if probing a sphere of constant neighbor radius.

The weight of an edge is determined by the distance between the two points that it connects. Since the overall distance metric of the data manifold is unknown, UMAP calculates a unique distance metric for each point locally by using Riemannian geometry. The Euclidean distance between any given point and one of its neighbors is normalized by the Euclidean distance to that point's nearest neighbor. Therefore a point's nearest neighbor will always have a distance of 1. However, because each point has its own unique distance metric, distances from the perspective of different points are incompatible with each other.

To make these local distance metrics and edge weights comparable with one another, UMAP sets the ``true'' edge weight as the fuzzy union of the two individual weights: $w = w_a + w_b - w_a \cdot w_b$. As a result, a weight $w$ represents the probability that an edge should exist connecting points $a$ and $b$, and the entire resulting graph codifies the ``fuzzy connectivity'' of the original high-dimensional space.

After constructing this fuzzy graph, UMAP finds a low-dimensional latent space that preserves the majority of these connections. The dimensionality of this latent space is controlled by the \texttt{n\_components} input parameter, and is commonly set at a dimension of 2 or 3 for easy visualization.

In the final embedding, the minimum separation between points is set by the user with the \texttt{min\_dist} parameter. Low values create clumpier embeddings that are better for discerning fine-grained structure, while high values prioritize the global topological structure of the data instead.

The embedding is initialized with a spectral graph structure and then varied stochastically, optimizing the embedding to have the most similar fuzzy topological representation as the original high-dimensional space, calculated by minimizing cross entropy. In the latent space, minimizing the algorithm's cross entropy provides an attractive force between data points that are connected by an edge that has a high probability of existing in the high-dimensional space, and a repulsive force between points that are connected by a low-probability edge. Therefore, similar data points are placed close together and dissimilar points are distanced in the resulting embedding.

\subsection{Interpretation and performance}

The axes of a UMAP-created embedding were not designed to be interpretable \citep{UMAP}. While the relative positioning of points within the embedding are meaningful, their numerical distances and coordinates are arbitrary and do not correspond to any statistical or scientific feature. UMAP is a stochastic algorithm that uses randomness to speed up its calculations, meaning that different UMAP runs can result in slightly different embeddings \citep{UMAP}. To make the results of UMAP fully reproducible, the user must set a consistent value for the \texttt{random\_state} parameter. Without a set value for \texttt{random\_state}, UMAP uses multiple threads in parallel to conduct its layout optimization. This occurs in a non-deterministic order and the optimization updates are no longer reproducible.

Unsupervised machine learning methods like UMAP are particularly good for labeling or classifying data that do not have clear-cut identities. For example, supervised machine learning algorithms that require examples of pre-labeled data are unsuited to working with data that should ascribed with multiple labels or characteristics, as they necessarily assign objects with a single science-case-specific label (e.g. ``AGN'', ``star-forming galaxy'', ``merging galaxy''). In contrast, UMAP has no input labels to be influenced by.

\subsection{Usage in astronomy}

With the rise in popularity of more advanced machine learning models in astronomy, UMAP is often only used to visualize the high-dimensional output of feature extraction conducted with other machine learning strategies, such as generative adversarial networks (GANs), contrastive learning, and foundation models  \citep[e.g. ][]{2021ApJ...911L..33H, 2021MNRAS.508.2946S, 2026MNRAS.553g1998X, 2026A&A...712A.179B, JianiLearningJWSTFoundation2026}. However, UMAP can also provide useful scientific analysis on its own \citep[e.g.][]{clarke_sdss, variablestars_umap, waves_umap, stellarpops_umap, tng_umap}. UMAP is also fairly simple to apply to a new dataset and provides a quick payoff --- after data preprocessing, it takes UMAP just 32 seconds to reduce a dataset of 99,096 objects from 22 dimensions to 3 dimensions on an Apple M2 processor (see Section \ref{sec:results}). Note that this runtime does not include the $\sim$10-second numba compiling cost associated with running UMAP for the first time in a fresh kernel.

\section{Spectra of mini-quenched candidates} \label{sec:spectra}

\begin{figure*}
    \centering
    \includegraphics[width=\linewidth]{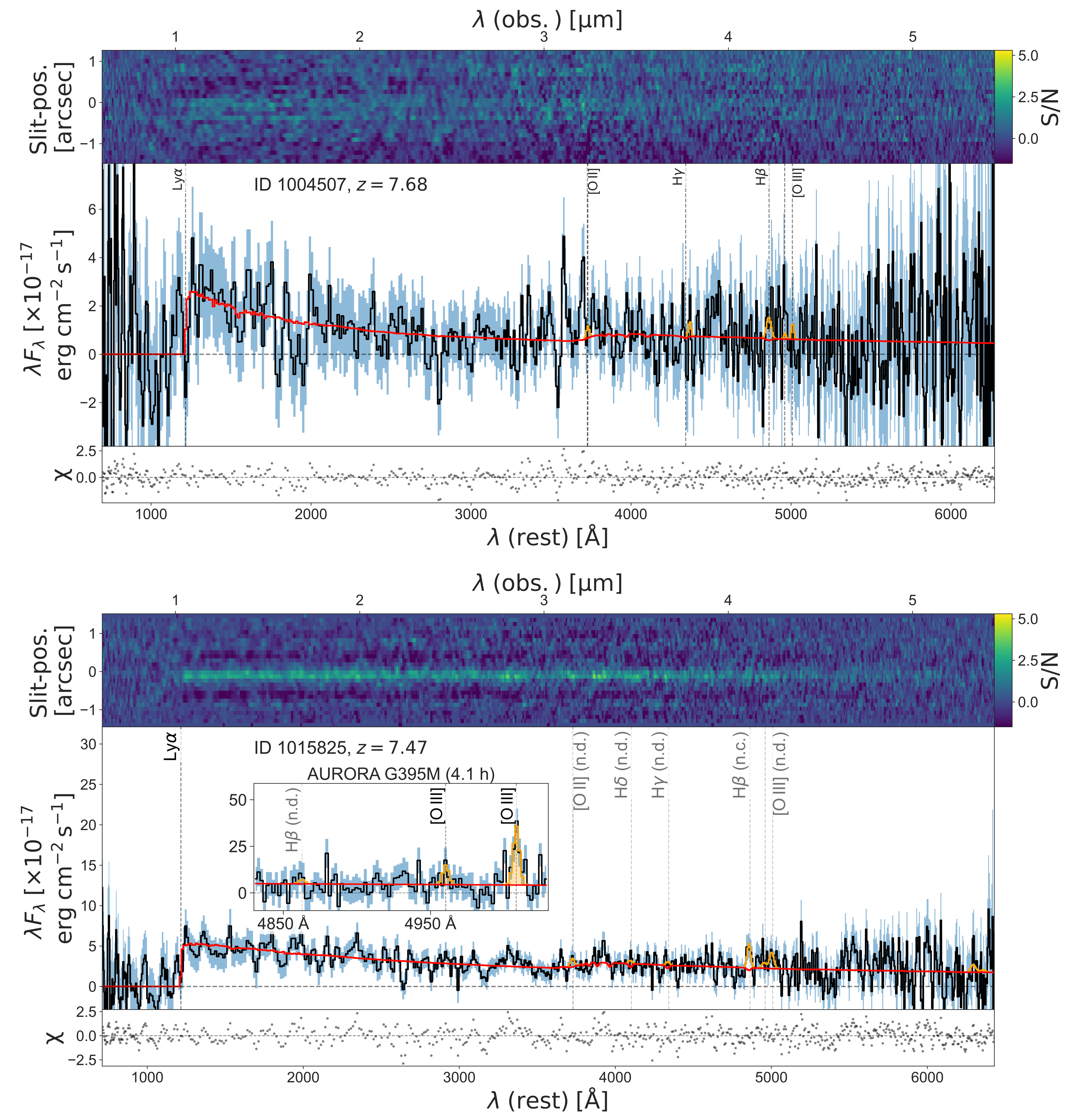}
    \caption{NIRSpec/PRISM spectra from JADES Data Release 4 \citep{jades_overview, Bunker2024, DEugenio2025, Curtis-Lake2026, Scholtz2026} of three mini-quenched galaxy candidates found with GalaxyFriends. Fits from pPXF \citep{ppxf} are shown in red. The inset zoom-ins for Objects 1015825 is from the Cycle 1 JWST/NIRSpec AURORA program \citep{Shapley2025}. Detected lines (S/N $>$ 3) are shaded in yellow and non-detections are marked as not detected (n.d.). PRISM line detections that are not confirmed by the G395M grating spectra are marked as not confirmed (n.c.).}
    \label{fig:spectra}
\end{figure*}

Figure \ref{fig:mini-quenched-tobias} was derived from the JWST/NIRSpec spectra and pPXF fits presented in this section. Emission-line fluxes and S/N were measured from line fits to these spectra; lines with S/N $> 3$ are considered detected, and non-detections are given as $3\sigma$ upper limits. Both candidates in Figure \ref{fig:mini-quenched-tobias} have JADES DR4 NIRSpec/PRISM spectra, presented in Figure \ref{fig:spectra}.

The PRISM spectrum for Object 1004507 is shallow (2.6 h). The spectrum shows a Ly$\alpha$ break and a faint continuum, but no lines are detected.

The PRISM spectrum (3.4 h) for Object 1015825 shows a clear Ly$\alpha$ break. Object 1015825 also includes a spectrum from Assembly of the Ultradeep Rest-optical Observations Revealing Astrophysics (AURORA) Cycle 1 JWST/NIRSpec program \citep{Shapley2025} taken with the G395M disperser (4.1 h). A zoom-in of H$\beta$ and [O\,\textsc{iii}]$\lambda\lambda$4959,5007 from this spectrum is shown as an inset in Figure \ref{fig:spectra}. The H$\beta$-like feature the PRISM spectrum fit picks up is not confirmed by the deep AURORA G395M spectrum, so the PRISM detection is most likely noise.

\bibliography{main}{}
\bibliographystyle{aasjournalv7}

\end{document}